\documentclass{article} \usepackage{iclr2027_conference,times}

\usepackage{amsmath,amsfonts,bm}

\def\eqref#1{equation~\ref{#1}}

\def\1{\bm{1}}

\DeclareMathAlphabet{\mathsfit}{\encodingdefault}{\sfdefault}{m}{sl}
\SetMathAlphabet{\mathsfit}{bold}{\encodingdefault}{\sfdefault}{bx}{n}

\usepackage{hyperref}
\usepackage{url}
\usepackage{booktabs}       \usepackage{caption}
\usepackage{graphicx}
\usepackage[table]{xcolor} \usepackage{nicefrac}
\usepackage{diagbox}

\title{PI-EMG: \\Enhancing Surface Electromyographic \\Decoding using Privileged Information}

\author{\begin{tabular}[t]{@{}l@{}}
Hannah Y. Lee\textsuperscript{1}, Nima Hadidi\textsuperscript{1}, \\
Ebrahim Feghhi, Michael Yuan, \& Jonathan C. Kao \\
\normalfont University of California, Los Angeles \\
\normalfont Los Angeles, CA, USA
\end{tabular}}

\newcommand{\dpos}{\ensuremath{\Delta}Pos}

\iclrfinalcopy 
\begin{document}

\maketitle

\begingroup
\renewcommand\thefootnote{1}
\footnotetext{Equal contribution.}
\endgroup

\begin{abstract}
The \textit{emg2pose} benchmark facilitates training generic models for surface electromyography (sEMG) hand pose decoding, which can be used for novel intuitive human-computer interaction modalities.
This benchmark defines two tasks: tracking, where hand pose is predicted from sEMG starting from a ground-truth initial pose, and regression, where the initial pose is not provided.
After stabilizing position training, position decoding reduced tracking errors by 3.5\%~--~5.1\% relative to matched velocity models.
On the regression task, we find that initial pose conditioning provides valuable privileged information (PI), with multi-task tracking and regression training reducing regression task error by 5.3\%~--~8.0\% for position decoding. Other privileged information that is not available at test time, such as metadata, can also be used to enhance training.
To take advantage of metadata such as user ID and sample ID, we implemented Metadata-conditioned Layers (McLayers), which stochastically use either metadata-conditioned mappings or generic mappings during training, but default to generic mappings at test-time.
McLayers improved \textit{emg2pose} performance by 1.3\%~--~6.8\% vs. an optimized baseline.
Our model, PI-EMG, incorporates architecture and hyperparameter optimization, multi-task training, and train-time metadata-conditioning, to reduce causal pose decoding angular and landmark distance error by 8.8\% -- 16.4\% relative to the vemg2pose baseline across tracking and regression for unseen users and/or movements.
PI-EMG therefore achieves a new published state-of-the-art for causal sEMG decoding on the \textit{emg2pose} benchmark.
Likewise, for the \textit{emg2qwerty} benchmark, which evaluates two-handed sEMG typing, adding user-wise McLayers to prior published state-of-the-art models reduced beam search character error rates by 7.5~--~13.1\% for unseen users.
\end{abstract}

\section{Introduction}
Surface electromyography (sEMG) is a promising input modality for hand-based spatial interactions in human-computer interaction and prosthetic control, as it directly represents muscle activations and therefore does not rely on cameras or finger-worn devices.
Ideally, sEMG devices should perform well on new users without expensive calibration, which requires training from many users \citep{kaifosh2025generic}.
Recently, the \textit{emg2pose} benchmark \citep{salter2024emg2pose} was released with that goal, containing 370 hours of paired sEMG and joint angles from 193 users, the largest of its kind.
\textit{emg2pose} evaluates generalization for three conditions: held-out users, held-out movement sequences (``stages''), and held-out stages on held-out users. Within these conditions, it evaluates performance when ground-truth initial pose is provided (the tracking task) or omitted (the regression task).
The tracking task reflects scenarios in which an initial pose can be established, such as by prompting or by observation with computer vision, whereas the regression task better reflects EMG-only cases where an initial pose is not prompted and computer vision is not available.

We first optimized the architecture and hyperparameters of \citeauthor{salter2024emg2pose}'s models.
We found that position models can perform the tracking task better than velocity integration, contrary to \citeauthor{salter2024emg2pose}'s observations.
A third approach, $\Delta$Pos, that predicts the total displacement from a fixed reference, performed better than both.

Next, we identified ways to incorporate additional information into training.
The tracking and regression tasks are complementary, and differ only in the presence or absence of initial pose, respectively.
This motivates simultaneously learning both tasks in a multi-task (MT) learning setting \citep{caruana1997multitask}, such that the model can glean network dynamics from tracking to benefit regression.
From the perspective of the regression task, the tracking initial pose acts as privileged information (PI) available only during training \citep{vapnik2009new}.
Empirically, this improved performance by 5.3\% -- 8.0\% for regression and did not improve tracking.

Variations in physiology and sensor placement are considered to be nuisance variables \citep{kaifosh2025generic, li2026cross}, such that the network must account for diverse input-output distributions across users and examples.
We directly encode this variation into the training process using \textit{Metadata-conditioned Layers} (McLayers) that modulate the electrode and feature spaces of the model on a per-user or per-sample basis.
During training, features are stochastically routed through either generic or metadata-conditioned mappings, with generic mappings used during inference.
This encourages the network to simultaneously learn features that represent each user and sample, along with a generic representation for all users.
As a result, McLayers reduced error metrics by 1.3\% -- 6.8\% on \textit{emg2pose} for tracking and regression tasks.
McLayers also reduced the character error rate (CER) on a separate sEMG-based typing task, \textit{emg2qwerty} \citep{sivakumar2024emg2qwerty}, by 4.1\%~--~13.1\%, across greedy and beam search decoding.

\section{Related Work}
\textbf{sEMG decoding.} 
The \textit{emg2pose} benchmark evaluates generalization of sEMG decoding to new users and movements \citep{salter2024emg2pose}.
Other work instead applies the \textit{emg2pose} dataset toward tendon-based control, tokenized pose prediction, and pose-informed representation learning with different tasks, data splits, or non-causal sEMG inputs \citep{VermaS-RSS-25, lovecchiovq, cui2025cpep, ICLR2026_f2167285, liu2026pose, chen2026physiowave, fasulo2025tinymyo, barmpas2025neurorvq, wang2026new, colot2026decoding}.
\citet{xie2026react} implement gradient-free fine-tuning on \textit{emg2pose} with per-user Feature-wise Linear Modulation (FiLM) layers \citep{perez2018film} applied to extracted features.
To our knowledge, \citet{salter2024emg2pose} remains the prior state-of-the-art for the standard \textit{emg2pose} benchmark.
The \textit{emg2qwerty} benchmark is a similarly large dataset that evaluates generalization for two-handed sEMG typing
\citep{sivakumar2024emg2qwerty, mehlman2025scaling, hadidi2026splashnet, ortone2026efficient}.

\textbf{Learning using privileged information.}
Learning using privileged information (LUPI) exploits \textit{privileged information} (PI) during training which is unavailable at test time \citep{vapnik2009new}, such as teacher-provided explanations.
Providing the initial pose during training but not inference is one such example.
TRAM and related methods use annotator-related and other metadata to improve learning when labels are noisy \citep{collier2022transfer, ortiz2023does}.
One finding was that adding random PI can reduce overfitting by enabling the network to learn a shortcut for predicting incorrectly labeled examples \citep{ortiz2023does}.
For McLayers, metadata-conditioning allows the network to learn shortcuts for modeling cross-user and cross-sample variability.

\textbf{User conditioning in neural decoding.}
Several works use ``Subject ID as metadata'' in electroencephalography (EEG) decoding \citep{li2026cross}, including adversarial methods to produce subject-invariant features \citep{ozdenizci2020learning, zhang2024cross, hwang2020subject} and various contrastive learning methods \citep{shen2022contrastive, kiyasseh2021clocs, wang2023contrast, wang2025lead, zheng2026fapex, musellim2022prototype}.
DResNet separates shared and subject-specific weights using adversarial learning, and uses shared weights for unseen subjects \citep{ma2019reducing, ma2019depersonalized}.
NeuroDyGait learns session-specific weights and uses an attention mechanism to combine them for out-of-domain prediction \citep{fu2026eeg}.
Adversarial and contrastive approaches have similarly been applied to sEMG decoding \citep{yang2025calibration, rafiei2026conservative, kim2024cross}.
Other methods apply losses at the sample-level, such as the ``contrast everything'' approach \citep{wang2023contrast, wang2025lead}.
McLayers train generic and user-conditioned mappings by randomly dropping conditioning information, similar to classifier-free guidance for image generation \citep{ho2022classifier}.
This approach removes the need for an additional loss function while still ensuring that the generic mapping generalizes to all users.

\section{Methods} 

\subsection{\textit{emg2pose} dataset}
The \textit{emg2pose} dataset \citep{salter2024emg2pose} contains 370 hours of paired sEMG (16 bipolar channels) and hand pose labels (20-DoF finger joint angles) from 193 users, with sEMG sampled at 2~kHz and hand pose labels upsampled from 60~Hz to 2~kHz.
Each user has an average of 3.9 distinct band placements on the distal forearm (``sessions'').
Pose estimation is trained and evaluated under two conditions: tracking, where an initial pose $\mathbf{y}_0 \in \mathbb{R}^{20}$ is input to the decoder, and regression, where no initial pose is given.
Decoding for left and right hands is evaluated separately.

\subsection{Position and Velocity emg2pose models} \label{emg2pose_model}
The emg2pose and vemg2pose models are composed of a convolutional neural network (CNN) feature extractor and an output ``decoder'' module \citep{salter2024emg2pose}.
This CNN is composed of standard temporal convolutions and time-depth separable (TDS) convolutions \citep{hannun2019sequence}, and has a causal receptive field of 0.895~s and output frequency of 25~Hz (\ref{emg2pose_architecture}).
These features are linearly upsampled to 50~Hz, then input to the decoder module.

\citeauthor{salter2024emg2pose}'s emg2pose and vemg2pose architectures differ primarily in this decoder module: emg2pose uses a multi-layer perceptron (MLP) to directly predict position, whereas vemg2pose uses a long short-term memory (LSTM) whose velocity outputs are integrated starting from the true initial position (tracking) or a predicted position (regression).
Outputs of both decoders are scaled by a scalar $s$.
For scaled decoder output $\mathbf{o}_t \in \mathbb{R}^{20}$, the pose prediction $\hat{\mathbf{y}}_t$ at time $t$ is represented by
\begin{align}
    \text{Pos:} & \quad \hat{\mathbf{y}}_t = \mathbf{o}_t, \label{eq:outputs} \\
    \text{Vel:} & \quad \hat{\mathbf{y}}_t = \hat{\mathbf{y}}_{t-1} + \mathbf{o}_t.
\end{align}

The decoder module has an input dimension of 84: 64 dimensions for CNN features and 20 dimensions for initial pose and pose feedback inputs.
On the first time step the decoder receives the initial pose (tracking) or a zero pose (regression), while on subsequent steps the decoder receives the last predicted position.
For regression, vemg2pose has 20 additional output dimensions for directly predicting positions for the first 250ms, $\hat{\mathbf{y}}_t = \tilde{\mathbf{o}}_t$, with velocity integration beginning thereafter.

\textbf{Pos and Vel models.}
Since the emg2pose MLP decoder lacks the stateful properties of an LSTM, we evaluated position models using the LSTM decoder module, such that both our position-based (``Pos'') and velocity-based (``Vel'') models use the same core architecture.
For regression, \citet{salter2024emg2pose} use an initial pose of zero for decoder inputs, which we replace with an initial pose proxy parameter that is shared among all samples, and is not used for velocity integration.

\textbf{Feedback ablation.} By default, the most recent hand pose prediction is concatenated to the CNN features as auto-regressive inputs to the decoder LSTM.
Although this feedback is useful to velocity models, as it provides a reference for the velocity at each time step, it is less useful for position models.
We tested models without this feedback (feedback ablation, $-$FB), by replacing it on all non-initial steps with the initial pose proxy.
For regression, feedback inputs are the same across time, and for tracking, the first feedback input reflects the true initial pose.

\subsection{$\Delta$Pos prediction} \label{sec:delta_prediction}
Delta-position prediction ($\Delta$Pos) predicts the change in position from a reference pose $\mathbf{r}$:
\begin{align}
    \text{\dpos{}:}\quad &\hat{\mathbf y}_t=\mathbf r+\mathbf o_t.
\end{align}
For tracking, the reference pose is set to the initial position, whereas for regression we train a reference pose parameter shared among all samples, distinct from the initial pose proxy.
This combines the initial pose grounding of velocity models with the resistance to error accumulation of position models.

\subsection{emg2pose training} \label{emg2pose_training}
We trained all models using PyTorch's AdamW with default $\beta$ and $\epsilon$ \citep{loshchilov2017decoupled}, with weight decay of 0.01 except on LayerNorm and McLayers.
We adopt the learning rate schedule of \citet{sivakumar2024emg2qwerty}: linear warmup from $10^{-8}$ to $10^{-3}$ over 10 epochs, followed by cosine decay to $10^{-6}$ over 140 epochs.
We used the same channel rotation data augmentation as \citet{salter2024emg2pose}, as well as their sample window random start time step offsets (\ref{emg2pose_architecture}).
Additional hyperparameters are listed in Table \ref{tab:emg2pose_hyperparameters}.

\subsection{Multi-task tracking and regression training}
In \citet{salter2024emg2pose}, models for the tracking and regression tasks were trained independently, i.e. in a single-task setting.
Since tracking and regression are strongly related, we jointly optimized them in a multi-task learning setting \citep{caruana1997multitask}.
The model used for regression decoding is thus able to benefit from the initial pose of the tracking task that would be privileged information for a single-task setting.
Specifically, we applied a loss function 
\begin{equation}
    \mathcal{L}_{\mathrm{multi}} = \lambda_{\mathrm{tracking}} \mathcal{L}_{\mathrm{tracking}} + \lambda_{\mathrm{regression}} \mathcal{L}_{\mathrm{regression}}
\end{equation}

where $\lambda_{\mathrm{tracking}}$ and $\lambda_{\mathrm{regression}}$ control the relative importance of each task.
In our case, $\mathcal{L}_{\mathrm{tracking}}$ and $\mathcal{L}_{\mathrm{regression}}$ were the same loss function as in \citet{salter2024emg2pose}, namely the weighted sum of the joint angle mean absolute error (MAE) loss (radians) and fingertip distance loss (mm), averaged over time $T$:
\begin{equation}
    \mathcal{L}_{\mathrm{task}} = \frac{1}{T} \sum_{t = 0}^{T-1} \Big( ||\hat{\mathbf{y}}_t - \mathbf{y}_t||_1 + \lambda_{\mathrm{tip}} \cdot \frac{1}{5} \sum_i ||\mathrm{FK}_{\mathrm{tip}}^i(\hat{\mathbf{y}}_t) - \mathrm{FK}_{\mathrm{tip}}^i(\mathbf{y}_t)||_2 \Big), \lambda_{\mathrm{tip}} = 0.01,
\end{equation}
where $\mathbf{y}_t, \hat{\mathbf{y}_t} \in \mathbb{R}^{20}$ are the target and predicted joint angles at output time step $t$, respectively, and $\mathrm{FK}_{\mathrm{tip}}^i(\mathbf{y}_t) \in \mathbb{R}^{3}$ is a vector representing the forward kinematics from joint angles $\mathbf{y}_t$ to the $i^{\text{th}}$ fingertip position.
Evaluation similarly defines the metrics
\begin{equation}
    \mathrm{AE} := \frac{1}{T} \sum_{t = 0}^{T-1} ||\hat{\mathbf{y}}_t - \mathbf{y}_t||_1, \hspace{12pt} \mathrm{LD} := \frac{1}{T} \sum_{t = 0}^{T-1} \frac{1}{17} \sum_j ||\mathrm{FK}_{\mathrm{L}}^j(\hat{\mathbf{y}}_t) - \mathrm{FK}_{\mathrm{L}}^j(\mathbf{y}_t)||_2 ,
\end{equation}
for MAE angular error (AE, $^\circ$) and landmark distance (LD, mm), where $\mathrm{FK}_{\mathrm{L}}^j(\mathbf{y}_t) \in \mathbb{R}^{3}$ is a vector representing the forward kinematics from joint angles $\mathbf{y}_t$ to the $j^{\text{th}}$ hand model landmark. Forward kinematics were temporally downsampled by a factor of 40 to reduce system memory usage, though we display formulas without downsampling for simplicity.
We report results for $\lambda_{\mathrm{tracking}} = 0.875$ and $\lambda_{\mathrm{regression}} = 0.125$ for multi-task models.

\begin{figure}[ht!]
  \centering
  \includegraphics[width=\textwidth]{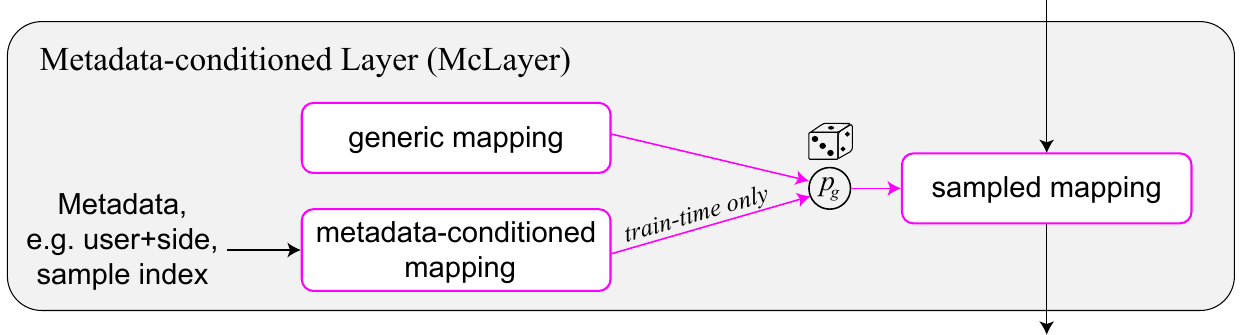}
  
  \caption{\textbf{Metadata-conditioned Layer (McLayer).} During training, features are randomly routed through a generic mapping with probability $p_g$ and through a metadata-conditioned mapping with probability $1 - p_g$.
  At test time, features are only routed through the generic mapping.
}
  \label{fig:metadata_layer}
\end{figure}

\subsection{Metadata-Conditioned Layer (McLayer)} Metadata is information that describes data, including the user ID and side (left vs. right hand), and can be considered privileged information if inference does not utilize this metadata.
All hands have unique anatomy, and thus have different sEMG signal distributions for a given kinematics trajectory.
It would therefore be reasonable to assume that the optimal network for each individual is also unique, else generalization to new users would be easily solved.
Personalized parameters are a common approach, with special consideration needed for unseen users \citep{ma2019depersonalized, fu2026eeg, lee2025fedemg}.

In order to balance user variability and generic optimization, we created Metadata-conditioned Layers (McLayers, Figure \ref{fig:metadata_layer}), which stochastically route to a generic mapping with probability $p_g$ or to metadata-conditioned mappings with probability $1 - p_g$, similar to the classifier-free guidance method \citep{ho2022classifier}.
During inference, we simply use the generic mapping.
We set $p_g = 0.25$ after testing various $p_g$ in preliminary experiments. 

For discrete user ID and hand side metadata, we assign unique parameters for each user-side pair to represent the individual muscle-electrode transfer functions and individualized feature importance.
These McLayers are placed before and after the CNN feature extractor, respectively.
We also applied McLayers at the sample level, with each training sample (i.e. window) having its own set of feature scale and bias parameters.
All mappings within each McLayer were initialized to the same transformation, identity, and did not have weight decay applied to them.
When the generic mapping is an identity transformation, this functions as a metadata-conditioned form of LayerDrop \citep{huang2016deep, fan2019reducing}.
Additionally, when the generic mapping is affine, it can often be merged with adjacent layers at inference to incur zero additional computational cost.
Although we used affine mappings, McLayers can also be generalized to more complex transformations, or layers where conditioning information can be represented as an embedding rather than as a discrete index.

\subsection{Causal \textnormal{TFiLM} layers}
Temporal Feature-wise Linear Modulation (TFiLM) \citep{birnbaum2019temporal, perez2018film} layers apply an element-wise scale and bias at each time step.
This allows the network to weight features in a time-varying manner.
We implemented causal TFiLM layers by average-pooling features at 50Hz with causal left-padding, then inputting the pooled features to a one-layer GRU with hidden dimension of 128.
GRU outputs were used to compute scale and bias arrays using a linear+sigmoid and a linear layer, respectively.
The scale and bias were then upsampled to match the inputs without violating causality, and applied element-wise.
When applicable, one TFiLM layer was placed after each of the first two convolution layers of the network (\ref{modified_emg2pose_architecture}).

\subsection{PI-EMG model}
\begin{figure}[t!]
  \centering
  \includegraphics[width=\textwidth]{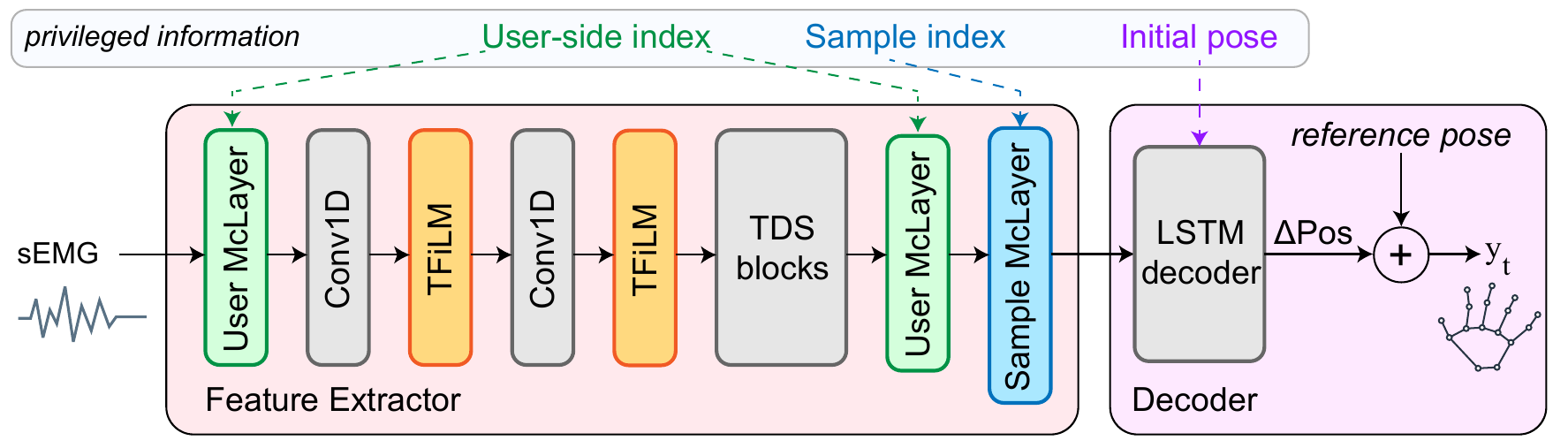}
  
  \caption{\textbf{PI-EMG architecture.} 
    PI-EMG predicts hand pose $y_t$ from sEMG, and follows the core architecture of emg2pose and vemg2pose \citep{salter2024emg2pose}, but
    adds metadata-conditioned layers (McLayers, Figure \ref{fig:metadata_layer}) and causal TFiLM layers.
    McLayers condition based on the user index and side information (i.e. per hand) or the sample index.
    PI-EMG additionally predicts the deviation from a reference pose rather than direct position or integrated velocity.
    This reference pose is the true initial pose when it is provided (tracking task) or a learned null parameter when it is not provided (regression task).
    This figure shows the PI-EMG-US variant, with both user-side McLayers and a sample McLayer.
  }
  \label{fig:pi_emg_architecture}
\end{figure}

We combine multi-task training, $\Delta$Pos prediction, McLayers, and causal TFiLM layers to produce the PI-EMG model, which uses privileged information to support sEMG decoder training (Figure \ref{fig:pi_emg_architecture}).
We report multiple variants: PI-EMG-U, which only has user-side McLayers, PI-EMG-S, which only has a sample-wise McLayer, and PI-EMG-US, which has both.
We also added 20 decoder input dimensions (new total of 104 dimensions) to persistently input the $\Delta$Pos reference position, which helps support longer-horizon decoding.

\subsection{\textit{emg2qwerty} benchmark} We evaluated the effect of McLayers on the \textit{emg2qwerty} task \citep{sivakumar2024emg2qwerty}, building off \citeauthor{ortone2026efficient}'s best model, S4D-large \citep{gu2022parameterization}, and \citeauthor{wang2026semg}'s best variant of their CNN-Conformer.
Compared to prior models, the S4D-large model is the most efficient, using 0.18 GMAC/s (Giga-Multiply-ACcumulate operations per second, 1 GMAC = $10^9$ MACs), whereas the CNN-Conformer uses an amortized 2.4 GMAC/s.
The \citet{mehlman2025scaling} Transformer tiny baseline uses 162 GMAC/s.
We inserted an affine user-side McLayer after the sEMG input of each respective model.
We also inserted an element-wise affine user McLayer prior to each model's output linear layer.
Sample McLayers were inserted after the second user McLayer, when applicable.
This modulates each model's electrode and output feature spaces, leaving the feature extractor itself unchanged.

\section{Results}

\subsection{Optimizing position-based emg2pose}
We found that the position-decoding model from \citet{salter2024emg2pose}, emg2pose, was suboptimal largely due to the choice of its decoder module and its hyperparameters.
The MLP decoder cannot contextualize sEMG features, sometimes performing worse than a static decoder (\ref{tab:tracking_regression_feedback_ablation_results_full}).
Additionally, position models with an LSTM decoder often get stuck in low-movement solutions when the scaling hyperparameter $s$ is too small, such as \citeauthor{salter2024emg2pose}'s default of $s=0.01$.
After increasing $s$ and tuning the optimizer (\ref{app:emg2pose_hyperparameters}, \ref{emg2pose_training}), position-predicting single-task Pos models for tracking and regression all achieved competitive performance (Table \ref{tab:tracking_regression_feedback_ablation_results}, Pos ST). Although, like \citet{salter2024emg2pose}, we find that position-decoding models predict less smooth trajectories, we also find that a simple speed-adaptive filter is sufficient to achieve smoothness on par with velocity-decoding models without loss of accuracy.

\subsection{Position and $\Delta$Pos decoding reduce tracking drift}
\begin{figure}[t!]
  \centering
  \includegraphics[width=\textwidth]{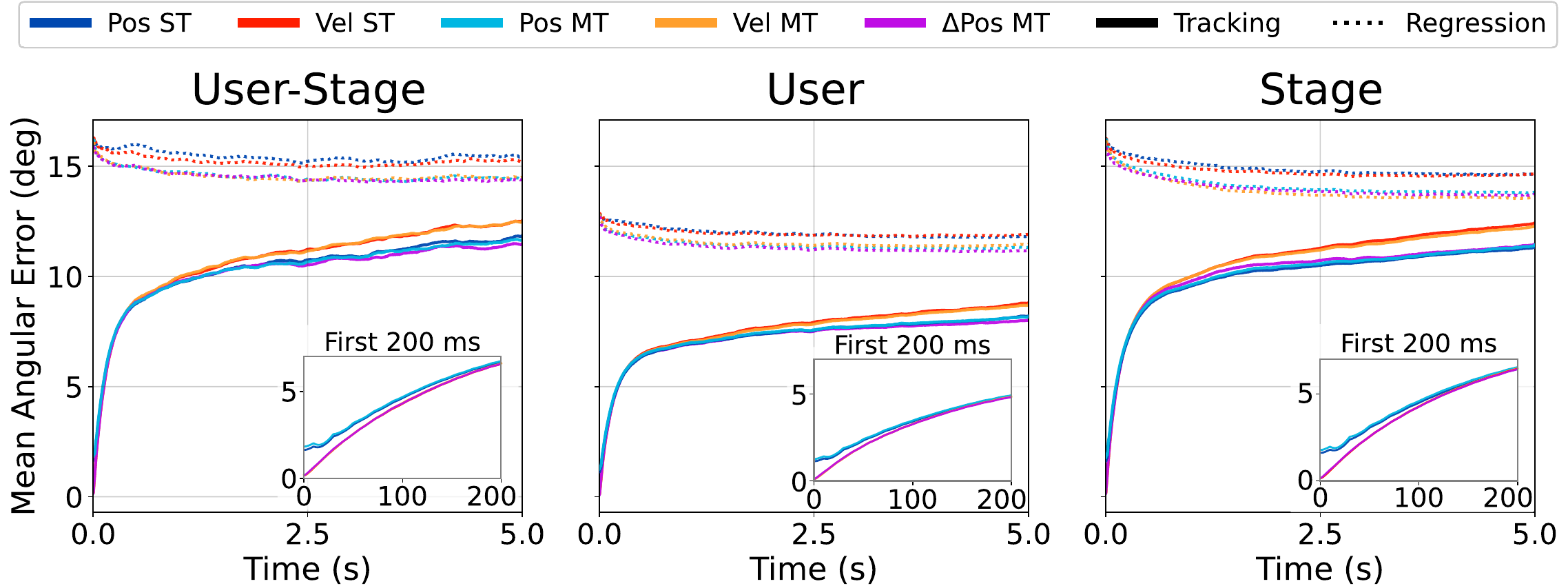}
  
  \caption{\textbf{Angular error at each relative time within the 5\,s evaluation windows, averaged across examples.} Solid and dotted lines denote Tracking and Regression. Insets show the first 200\,ms. These Pos, Vel, and \dpos{} models do not contain McLayers.}

  \label{fig:mae_timecourse}
\end{figure}

After hyperparameter optimization, our position-based models outperformed velocity models for tracking (Table \ref{tab:tracking_regression_feedback_ablation_results}).
Across generalization conditions, Pos ST reduced angular and landmark distance error by 3.5~--~5.1\% relative to Vel ST, and position outperformed velocity under both single- and multi-task training in every condition (all $p \leq 1.91 \times 10^{-6}$, paired Wilcoxon signed-rank tests across users for all conditions).
Investigating average angular errors over time demonstrates this difference: position models begin with higher error, but accumulate less error as time progresses (Figure \ref{fig:mae_timecourse}).

We speculate that velocity models are more prone to drift because the correct update depends on the preceding position estimate and must compensate for its errors. Position models instead target the true current pose directly, without requiring such error-dependent corrections.
Consistent with this difference, removing autoregressive pose feedback significantly degraded velocity decoding but not position decoding (all $p < 0.01$ for Vel; all $p > 0.05$ for Pos; paired Wilcoxon signed-rank tests across users; Table~\ref{tab:tracking_regression_feedback_ablation_results_full}).
Conversely, velocity models may have an advantage during the first few hundred milliseconds of tracking, when the pose likely remains close to its initial value. A near-zero velocity output preserves any pose, whereas position models must explicitly learn to reproduce each initial pose.

To capitalize on the advantages of both methods, we introduce \dpos{} models. $\Delta$Pos prediction models
achieve lower early tracking errors similar to those of velocity models, while maintaining the lower errors of position models for the rest of the trajectory (Figure \ref{fig:mae_timecourse}).
Persistently inputting the reference position also stabilizes long-horizon decoding ($>20$~s), without which the decoder often forgets the tracking reference position (Figure \ref{fig:long_decoding}).

\begin{table*}[t!]

\centering
\caption{Tracking and regression task mean absolute joint angular error (AE, $^\circ$) and mean landmark distance (LD, mm), mean $\pm$ sd across users, for single-task (ST), multi-task (MT), and feedback-ablated models ($-$FB).
Models either predicted and integrated velocity (Vel), predicted position (Pos), or predicted the difference in position from the reference initial position ($\Delta$Pos).
Feedback-ablation rows ($-$FB) are multi-task models trained without auto-regressive feedback.
}
\label{tab:tracking_regression_feedback_ablation_results}
\begin{tabular*}{\textwidth}{@{\extracolsep{\fill}}l c c c c c c}
\toprule
& \multicolumn{2}{c}{User-Stage} & \multicolumn{2}{c}{User} & \multicolumn{2}{c}{Stage} \\
\cmidrule(lr){2-3} \cmidrule(lr){4-5} \cmidrule(lr){6-7}
Model & AE ($^\circ$) & LD (mm) & AE ($^\circ$) & LD (mm) & AE ($^\circ$) & LD (mm) \\
\midrule

\multicolumn{2}{l}{\textbf{\citet{salter2024emg2pose}} \hypertarget{results_table}{\hyperlink{stage_eval}{$^\dagger$}}
} & \multicolumn{4}{c}{\textbf{\textit{Tracking}}} \\
\addlinespace[0.2em]
\addlinespace[0.2em]
emg2pose & $15.05{\scriptscriptstyle\,\pm\,1.22}$ & $20.69{\scriptscriptstyle\,\pm\,1.39}$ & $11.33{\scriptscriptstyle\,\pm\,1.10}$ & $14.75{\scriptscriptstyle\,\pm\,1.53}$ & $15.39{\scriptscriptstyle\,\pm\,1.50}$ & $20.88{\scriptscriptstyle\,\pm\,1.92}$ \\
vemg2pose & $11.03{\scriptscriptstyle\,\pm\,1.01}$ & $15.35{\scriptscriptstyle\,\pm\,1.46}$ & $7.70{\scriptscriptstyle\,\pm\,0.98}$ & $10.22{\scriptscriptstyle\,\pm\,1.54}$ & $11.20{\scriptscriptstyle\,\pm\,1.43}$ & $15.18{\scriptscriptstyle\,\pm\,1.81}$ \\
\arrayrulecolor{lightgray}
\cmidrule(lr){1-7}
\arrayrulecolor{black}
\multicolumn{7}{l}{\textbf{Ours}} \\
\addlinespace[0.2em]
Vel ST & $10.75{\scriptscriptstyle\,\pm\,0.93}$ & $14.82{\scriptscriptstyle\,\pm\,1.40}$ & $7.64{\scriptscriptstyle\,\pm\,0.94}$ & $10.02{\scriptscriptstyle\,\pm\,1.52}$ & $10.76{\scriptscriptstyle\,\pm\,1.34}$ & $14.43{\scriptscriptstyle\,\pm\,1.71}$ \\
Pos ST & $10.25{\scriptscriptstyle\,\pm\,0.93}$ & $14.18{\scriptscriptstyle\,\pm\,1.35}$ & $7.35{\scriptscriptstyle\,\pm\,0.92}$ & $9.67{\scriptscriptstyle\,\pm\,1.48}$ & $10.21{\scriptscriptstyle\,\pm\,1.32}$ & $13.73{\scriptscriptstyle\,\pm\,1.69}$ \\
\hspace{8pt} +MT & $10.29{\scriptscriptstyle\,\pm\,0.97}$ & $14.22{\scriptscriptstyle\,\pm\,1.37}$ & $7.36{\scriptscriptstyle\,\pm\,0.90}$ & $9.68{\scriptscriptstyle\,\pm\,1.46}$ & $10.28{\scriptscriptstyle\,\pm\,1.33}$ & $13.81{\scriptscriptstyle\,\pm\,1.70}$ \\
\hspace{16pt} $-$FB & $10.26{\scriptscriptstyle\,\pm\,0.98}$ & $14.21{\scriptscriptstyle\,\pm\,1.38}$ & $7.34{\scriptscriptstyle\,\pm\,0.90}$ & $9.66{\scriptscriptstyle\,\pm\,1.45}$ & $10.28{\scriptscriptstyle\,\pm\,1.35}$ & $13.82{\scriptscriptstyle\,\pm\,1.73}$ \\
$\Delta$Pos MT, $-$FB & $\textbf{10.12}{\scriptscriptstyle\,\pm\,0.98}$ & $\textbf{14.02}{\scriptscriptstyle\,\pm\,1.39}$ & $\textbf{7.27}{\scriptscriptstyle\,\pm\,0.91}$ & $\textbf{9.55}{\scriptscriptstyle\,\pm\,1.47}$ & $\textbf{10.10}{\scriptscriptstyle\,\pm\,1.36}$ & $\textbf{13.56}{\scriptscriptstyle\,\pm\,1.75}$ \\

\midrule 

\multicolumn{2}{l}{\textbf{\citet{salter2024emg2pose}}} & \multicolumn{4}{c}{\textbf{\textit{Regression}}} \\
\addlinespace[0.2em]
emg2pose & $15.57{\scriptscriptstyle\,\pm\,1.30}$ & $21.49{\scriptscriptstyle\,\pm\,1.71}$ & $12.57{\scriptscriptstyle\,\pm\,1.30}$ & $16.28{\scriptscriptstyle\,\pm\,1.81}$ & $15.17{\scriptscriptstyle\,\pm\,1.59}$ & $20.53{\scriptscriptstyle\,\pm\,2.13}$ \\
vemg2pose & $15.63{\scriptscriptstyle\,\pm\,1.37}$ & $21.30{\scriptscriptstyle\,\pm\,1.87}$ & $12.24{\scriptscriptstyle\,\pm\,1.34}$ & $15.82{\scriptscriptstyle\,\pm\,1.90}$ & $15.22{\scriptscriptstyle\,\pm\,1.58}$ & $20.38{\scriptscriptstyle\,\pm\,2.07}$ \\
\arrayrulecolor{lightgray}
\cmidrule(lr){1-7}
\arrayrulecolor{black}
\multicolumn{7}{l}{\textbf{Ours}} \\
Vel ST & $15.35{\scriptscriptstyle\,\pm\,1.32}$ & $20.92{\scriptscriptstyle\,\pm\,1.87}$ & $12.17{\scriptscriptstyle\,\pm\,1.31}$ & $15.58{\scriptscriptstyle\,\pm\,1.85}$ & $14.62{\scriptscriptstyle\,\pm\,1.65}$ & $19.62{\scriptscriptstyle\,\pm\,2.21}$ \\
Pos ST & $15.47{\scriptscriptstyle\,\pm\,1.30}$ & $21.29{\scriptscriptstyle\,\pm\,1.82}$ & $12.19{\scriptscriptstyle\,\pm\,1.27}$ & $15.79{\scriptscriptstyle\,\pm\,1.80}$ & $14.96{\scriptscriptstyle\,\pm\,1.63}$ & $20.23{\scriptscriptstyle\,\pm\,2.15}$ \\
\hspace{8pt} +MT & $14.58{\scriptscriptstyle\,\pm\,1.29}$ & $19.78{\scriptscriptstyle\,\pm\,1.83}$ & $11.54{\scriptscriptstyle\,\pm\,1.19}$ & $14.74{\scriptscriptstyle\,\pm\,1.64}$ & $14.02{\scriptscriptstyle\,\pm\,1.62}$ & $18.61{\scriptscriptstyle\,\pm\,2.16}$ \\
\hspace{14pt} $-$FB & $\textbf{14.47}{\scriptscriptstyle\,\pm\,1.25}$ & $19.69{\scriptscriptstyle\,\pm\,1.87}$ & $\textbf{11.51}{\scriptscriptstyle\,\pm\,1.19}$ & $\textbf{14.66}{\scriptscriptstyle\,\pm\,1.63}$ & $14.02{\scriptscriptstyle\,\pm\,1.61}$ & $18.64{\scriptscriptstyle\,\pm\,2.16}$ \\
$\Delta$Pos MT, $-$FB & $14.49{\scriptscriptstyle\,\pm\,1.29}$ & $\textbf{19.60}{\scriptscriptstyle\,\pm\,1.94}$ & $11.57{\scriptscriptstyle\,\pm\,1.20}$ & $14.68{\scriptscriptstyle\,\pm\,1.60}$ & $\textbf{13.89}{\scriptscriptstyle\,\pm\,1.63}$ & $\textbf{18.31}{\scriptscriptstyle\,\pm\,2.16}$ \\

\bottomrule
\end{tabular*}
\end{table*}

\subsection{Tracking from an initial pose grounds learned regression dynamics} 

Multi-task training (MT) substantially improves regression for both position and velocity decoding, with little effect on tracking performance (Tables~\ref{tab:tracking_regression_feedback_ablation_results} and~\ref{tab:tracking_regression_feedback_ablation_results_full}).
Across generalization conditions, MT training angular and landmark distance error for regression by 5.3~--~8.0\% relative to the corresponding single-task models for position decoding, with a smaller trend of 4.4\%~--~6.6\% for velocity decoding.
All paired comparisons were significant ($p \leq 1.91 \times 10^{-6}$, paired Wilcoxon signed-rank tests across users for all conditions).
Although single-task and multi-task models start with similarly high amounts of error during regression, this error reduces more quickly for multi-task models, especially in the first 1~s (Figure~\ref{fig:mae_timecourse}).
Multitask training improves not only accuracy but also smoothness on the regression task (Figures \ref{fig:traces} and \ref{fig:filter_tradeoff}).
We speculate that tracking facilitates learning hand-pose dynamics by providing the ground-truth initial pose, rather than requiring models to infer both the initial pose and subsequent movement.

\subsection{Early feature adaptation with Causal TFiLM layers improves decoding}
Causal TFiLM layers increase the ability of the feature extractor to adapt to inputs in a time-varying manner.
These layers moderately improved performance across all conditions (Table \ref{tab:delta_pi_emg}).
To understand whether this improvement was due to architectural difference or simply due to increased computation, we conducted an experiment such that the resulting model had a similar FLOP count to the model without TFiLM layers by reducing the decoder LSTM hidden size (Table \ref{tab:id_hdim_results}).
The FLOPs-adjusted model did not perform significantly differently from the unadjusted model ($p > 0.06$ for all comparisons, paired Wilcoxon signed rank test), indicating that the early-feature contextual adaptation of the TFiLM layers more efficiently reduces error than placing that computational capacity in the LSTM decoder.

\subsection{Metadata-Conditioned Layers improve generalization}
McLayers improved generalization both on models with TFiLM layers (Table \ref{tab:delta_pi_emg}) and without (Table \ref{tab:delta_mclayers_all}).
For seen users (stage generalization), we report results using generic mappings; we additionally display results using personalized mappings in the Appendix (Table \ref{tab:subject_params_results}).
McLayers applied on inputs and on CNN features both contribute toward this improvement (Table \ref{tab:delta_mclayers_all}).
While both user-side and sample McLayers significantly improved performance, models with user-side McLayers usually performed better.
This suggests that the conditioning with structured metadata may be more beneficial than conditioning over the variability of all training samples.
We also found that McLayers outperformed TRAM \citep{collier2022transfer}, another method which trains using privileged information, and DResNet \citep{ma2019reducing}, which learns both shared and user-specific parameters. (\ref{app:existing_methods}).

As a further demonstration, we tested McLayers on the \textit{emg2qwerty} sEMG typing task \citep{sivakumar2024emg2qwerty}.
Rather than continuous hand pose estimation, \textit{emg2qwerty} tests models' ability to predict the characters in typed words using sEMG.
The output of each model is then decoded in a greedy manner or using beam search with a 6-gram character language model (LM).
We first found that adding gradient clipping to \citeauthor{ortone2026efficient}'s S4D-large model moderately improved decoding performance.
Adding user McLayers to S4D-large and \citeauthor{wang2026semg}'s CNN-Conformer substantially improved decoding for unseen users, decreasing CERs by 9.9\% (greedy) and 13.1\% (beam search) for S4D-large and by 4.1\% (greedy) and 7.5\% (beam search) for CNN-Conformer, achieving new state-of-the-art zero-shot decoding results (Table \ref{tab:emg2qwerty_results}).
This demonstrates the transferability of McLayers to multiple sEMG decoding frameworks and architectures.

\begin{table*}[t!]
\caption{
Tracking and regression MAE angular error (AE, $^\circ$) and mean landmark distance (LD, mm) for various $\Delta$Pos models (\ref{sec:delta_prediction}).
Stage results use generic parameters.
Results for \citet{salter2024emg2pose} are their best scores (\ref{app:evaluation}).
All PI-EMG models achieved significantly better scores than $\Delta$Pos, TFiLM (paired Wilcoxon signed-rank test, $p < 4.9\times10^{-4}$ for all comparisons).
The $\Delta$Pos, TFiLM and PI-EMG models use persistent reference inputs; the plain $\Delta$Pos baseline does not (Table \ref{tab:reference_pose}).
}
\label{tab:delta_pi_emg}
\begin{tabular*}{\textwidth}{@{\extracolsep{\fill}}l c c c c c c}
\toprule
& \multicolumn{2}{c}{User-Stage} & \multicolumn{2}{c}{User} & \multicolumn{2}{c}{Stage} \\
\cmidrule(lr){2-3} \cmidrule(lr){4-5} \cmidrule(lr){6-7}
Model & AE ($^\circ$) & LD (mm) & AE ($^\circ$) & LD (mm) & AE ($^\circ$) & LD (mm) \\
\midrule

\multicolumn{7}{c}{\textbf{\textit{Tracking}}} \\
\citeauthor{salter2024emg2pose} & $11.03{\scriptscriptstyle\,\pm\,1.01}$ & $15.35{\scriptscriptstyle\,\pm\,1.46}$ & $7.70{\scriptscriptstyle\,\pm\,0.98}$ & $10.22{\scriptscriptstyle\,\pm\,1.54}$ & $11.20{\scriptscriptstyle\,\pm\,1.43}$ & $15.18{\scriptscriptstyle\,\pm\,1.81}$ \\
\arrayrulecolor{lightgray}
\cmidrule(lr){1-7}
\arrayrulecolor{black}
$\Delta$Pos & $10.12{\scriptscriptstyle\,\pm\,0.98}$ & $14.02{\scriptscriptstyle\,\pm\,1.39}$ & $7.27{\scriptscriptstyle\,\pm\,0.91}$ & $9.55{\scriptscriptstyle\,\pm\,1.47}$ & $10.10{\scriptscriptstyle\,\pm\,1.36}$ & $13.56{\scriptscriptstyle\,\pm\,1.75}$ \\

$\Delta$Pos, TFiLM & $9.97{\scriptscriptstyle\,\pm\,1.00}$ & $13.77{\scriptscriptstyle\,\pm\,1.38}$ & $7.20{\scriptscriptstyle\,\pm\,0.92}$ & $9.45{\scriptscriptstyle\,\pm\,1.49}$ & $9.95{\scriptscriptstyle\,\pm\,1.34}$ & $13.32{\scriptscriptstyle\,\pm\,1.70}$ \\
\arrayrulecolor{lightgray}
\cmidrule(lr){1-7}
\arrayrulecolor{black}

\makebox[0pt][l]{\textbf{PI-EMG}} \\
\addlinespace[0.2em]
PI-EMG-U & $9.53{\scriptscriptstyle\,\pm\,0.90}$ & $13.07{\scriptscriptstyle\,\pm\,1.27}$ & $6.99{\scriptscriptstyle\,\pm\,0.86}$ & $9.10{\scriptscriptstyle\,\pm\,1.40}$ & $9.65{\scriptscriptstyle\,\pm\,1.30}$ & $12.86{\scriptscriptstyle\,\pm\,1.65}$ \\
PI-EMG-S & $9.68{\scriptscriptstyle\,\pm\,0.93}$ & $13.28{\scriptscriptstyle\,\pm\,1.32}$ & $7.02{\scriptscriptstyle\,\pm\,0.86}$ & $9.14{\scriptscriptstyle\,\pm\,1.41}$ & $9.61{\scriptscriptstyle\,\pm\,1.29}$ & $12.77{\scriptscriptstyle\,\pm\,1.65}$ \\
PI-EMG-US & $\textbf{9.42}{\scriptscriptstyle\,\pm\,0.90}$ & $\textbf{12.83}{\scriptscriptstyle\,\pm\,1.26}$ & $\textbf{6.93}{\scriptscriptstyle\,\pm\,0.84}$ & $\textbf{8.99}{\scriptscriptstyle\,\pm\,1.36}$ & $\textbf{9.59}{\scriptscriptstyle\,\pm\,1.30}$ & $\textbf{12.71}{\scriptscriptstyle\,\pm\,1.63}$ \\

\midrule 

\multicolumn{7}{c}{\textbf{\textit{Regression}}} \\
\citeauthor{salter2024emg2pose} & $15.57{\scriptscriptstyle\,\pm\,1.30}$ & $21.30{\scriptscriptstyle\,\pm\,1.87}$ & $12.24{\scriptscriptstyle\,\pm\,1.34}$ & $15.82{\scriptscriptstyle\,\pm\,1.90}$ & $15.17{\scriptscriptstyle\,\pm\,1.59}$ & $20.38{\scriptscriptstyle\,\pm\,2.07}$ \\
\arrayrulecolor{lightgray}
\cmidrule(lr){1-7}
\arrayrulecolor{black}
$\Delta$Pos & $14.49{\scriptscriptstyle\,\pm\,1.29}$ & $19.60{\scriptscriptstyle\,\pm\,1.94}$ & $11.57{\scriptscriptstyle\,\pm\,1.20}$ & $14.68{\scriptscriptstyle\,\pm\,1.60}$ & $13.89{\scriptscriptstyle\,\pm\,1.63}$ & $18.31{\scriptscriptstyle\,\pm\,2.16}$ \\

$\Delta$Pos, TFiLM & $14.29{\scriptscriptstyle\,\pm\,1.39}$ & $19.24{\scriptscriptstyle\,\pm\,2.05}$ & $11.38{\scriptscriptstyle\,\pm\,1.18}$ & $14.37{\scriptscriptstyle\,\pm\,1.58}$ & $13.69{\scriptscriptstyle\,\pm\,1.63}$ & $18.00{\scriptscriptstyle\,\pm\,2.15}$ \\

\arrayrulecolor{lightgray}
\cmidrule(lr){1-7}
\arrayrulecolor{black}

\makebox[0pt][l]{\textbf{PI-EMG}} \\
\addlinespace[0.2em]

PI-EMG-U & $\textbf{13.49}{\scriptscriptstyle\,\pm\,1.32}$ & $\textbf{17.95}{\scriptscriptstyle\,\pm\,1.88}$ & $11.03{\scriptscriptstyle\,\pm\,1.10}$ & $\textbf{13.76}{\scriptscriptstyle\,\pm\,1.48}$ & $13.28{\scriptscriptstyle\,\pm\,1.61}$ & $17.28{\scriptscriptstyle\,\pm\,2.10}$ \\

PI-EMG-S & $13.75{\scriptscriptstyle\,\pm\,1.36}$ & $18.41{\scriptscriptstyle\,\pm\,2.04}$ & $11.11{\scriptscriptstyle\,\pm\,1.15}$ & $13.93{\scriptscriptstyle\,\pm\,1.52}$ & $\textbf{13.16}{\scriptscriptstyle\,\pm\,1.57}$ & $\textbf{17.12}{\scriptscriptstyle\,\pm\,2.07}$ \\
PI-EMG-US & $13.54{\scriptscriptstyle\,\pm\,1.29}$ & $18.09{\scriptscriptstyle\,\pm\,1.93}$ & $\textbf{11.01}{\scriptscriptstyle\,\pm\,1.02}$ & $13.81{\scriptscriptstyle\,\pm\,1.37}$ & $13.51{\scriptscriptstyle\,\pm\,1.63}$ & $17.64{\scriptscriptstyle\,\pm\,2.10}$ \\

\bottomrule
\end{tabular*}
\end{table*}

\section{Discussion}
In this work, we present several key findings for sEMG decoding.
First, position decoding can outperform velocity decoding for sEMG hand pose estimation, as it is more resistant to accumulated errors.
Delta-position decoding unifies the advantages of both approaches.
Second, exploiting privileged information in task structure can benefit lower-information tasks such as regression by joint training with higher-information tasks such as tracking.
Finally, stochastic metadata-conditioning improves generalization across both hand pose decoding and two-handed sEMG typing without increasing model complexity during inference.

\textbf{Initial pose information grounds regression dynamics}.
Successful decoding depends on learning hand pose dynamics, which describe state transitions from each time step to the next.
During tracking, the model is able to learn these dynamics without first recovering the initial state $\mathbf{y}_0$.
However, regression must instead learn these dynamics without knowing this initial state.
Introducing this conditioning information during training encourages the LSTM to mostly reflect the initial-pose-conditioned dynamics learned from tracking, producing smoother and more accurate trajectories during regression (Figures \ref{fig:traces} and \ref{fig:filter_tradeoff}).

\textbf{McLayers provide shortcuts for sample variability.}
McLayers allow shared weights to be optimized with mappings specialized to individual users or examples, while requiring the shared weights to remain useful with generic mappings.
One possible benefit is that specialized transformations accommodate variation that the shared model would otherwise have to fit entirely within its common representation.
Consistent with this interpretation, user identity was less linearly decodable from generic McLayer features than from an otherwise matched model without McLayers (26.6\% vs.\ 42.3\% balanced accuracy), while activating the user-specific mappings increased user decodability to 84.0\% (Figure \ref{fig:encoder_user_identity}).
The generic route then prevents training from depending exclusively on those transformations.
This is supported empirically, as a low default probability of $p_g=0.01$ performed worse than our default $p_g=0.25$ even for user-conditioned mappings (Table \ref{tab:subject_params_results}).
When user-identifying metadata is unavailable, sample-level McLayers may also improve generalization by absorbing variability.

\textbf{McLayers leverage both routing-induced stochastic regularization and privileged information structure.} 
User-conditioned McLayers utilize two key components: random routing and structured metadata.
To isolate the contribution of stochastic regularization resulting from random routing, we tested whether McLayers still improved generalization even when user metadata was randomized (\ref{app:controls}).
Randomizing metadata on each step significantly improved performance over the baseline (Tables \ref{tab:randomized_metadata}, \ref{tab:randomized_metadata_p_values}), supporting the view that the stochastic routing acts as a form of stochastic regularization.
Nevertheless, using McLayers with intact user and hand side metadata performed significantly better on unseen users vs. with randomized metadata, indicating that task-relevant metadata structure is also a critical component.
Thus, McLayers rely both on stochastic regularization and on metadata/privileged information structure to improve generalization on unseen users.

\begin{table*}[t!] 
\caption[Character error rates (CER, \%) on unseen users for \textit{emg2qwerty}.]{Character error rates (CER, \%) on unseen users (zero-shot) with greedy decoding and with a 6-gram character language model (LM).
We modified \citeauthor{ortone2026efficient}'s S4D-large model by adding User (+U) and Sample (+S) McLayers.
Note that the model from \citet{mehlman2025scaling} requires roughly $900 \times$ the computational cost of the S4D-large model from \citet{ortone2026efficient}.
 Standard deviations measure variation across seeds
 \hypertarget{emg2qwerty_table}{\hyperlink{emg2qwerty_eval}{*}}.
 }
\label{tab:emg2qwerty_results}
\begin{tabular*}{\textwidth}{@{\extracolsep{\fill}} lrr } 
\toprule
Model & Greedy zero-shot CER & 6-gram LM zero-shot CER \\
\midrule
TDS ConvNet \citep{sivakumar2024emg2qwerty} & 55.38 & 51.78 \\
SplashNet \citep{hadidi2026splashnet} & 44.78 & 35.67 \\
\makebox[0pt][l]{Distilled Transformer tiny \citep{mehlman2025scaling}} & $31.9 \pm 0.4$ & --- \\
S4D-large \citep{ortone2026efficient} & $42.7 \pm 0.6$ & $34.0 \pm 0.7$ \\
S4D-large +clip & $40.4 \pm 0.6$ & $32.0 \pm 0.7$ \\
S4D-large +clip +S & $40.9 \pm 1.0$ & $32.0 \pm 1.3$ \\ 
S4D-large +clip +U +S & $37.2 \pm 0.6$ & $28.2 \pm 0.8$ \\ 
S4D-large +clip +U & $36.4 \pm 0.6$ & $27.8 \pm 0.3$ \\ 
CNN-Conformer \citep{wang2026semg} & 29.6 & 19.9 \\
CNN-Conformer +U & $\textbf{28.4} \pm 0.8$ & $\textbf{18.4} \pm 0.9$\\
\bottomrule
\end{tabular*}
\end{table*}

\subsection{Limitations}

The evaluation in our work is limited to offline benchmarks, and we did not evaluate in any closed-loop settings.
Future work should include practical deployment to new users, as well as evaluating the relationship between performance and the amount of calibration data.
Additionally, the train-time parameter cost of McLayers scales with the number of metadata classes, potentially requiring solutions such as memory-mapped parameters.

\newpage
\subsection*{AI use statement}

In this work, we used generative AI to implement author-developed ideas by generating code for experiments and several figures.
We also used generative AI to provide feedback on research methodology, and for brainstorming, identifying relevant literature, and summarizing existing literature.
We did not use generative AI to
generate synthetic data sets, 
help develop theoretical models or conceptual frameworks, 
formulate mathematical claims, 
provide critical ingredients for proving mathematical claims, 
assist in the writing of proofs, 
propose or refine hypotheses, 
assist with translation, 
clean and reformat datasets, 
support qualitative and thematic data analysis, 
or interpret results. 
Generative AI was used to edit the paper and produce alternative drafts.
The authors take full responsibility for the final content of this work, including all code, figures, claims, and results.

\subsection*{Reproducibility statement}
The \href{https://github.com/facebookresearch/emg2pose}{\textit{emg2pose} dataset} is publicly available per its original paper.
Code used to produce these results is available on \href{https://github.com/hannah-y-lee/pi-emg}{GitHub}.
Models were trained on a server with 8 NVIDIA RTX 6000 PRO Blackwell GPUs, where each training run using 1 GPU typically completed in less than 1 day.

\bibliography{iclr2027_conference}
\bibliographystyle{iclr2027_conference}

\newpage
\appendix
\section{Appendix}
\setcounter{table}{0}
\renewcommand{\thetable}{A.\arabic{table}}
\setcounter{figure}{0} \renewcommand{\thefigure}{A.\arabic{figure}}

\subsection{Glossary of abbreviations}
\begin{table*}[h!]
\centering
\caption{Glossary of abbreviations.}
\label{tab:glossary}
\begin{tabular*}{\textwidth}{@{\extracolsep{\fill}}l p{200pt} r}
Abbreviation & Term & Reference \\
\midrule
sEMG & surface electromyography & \\
EEG & electroencephalography & \\
PI & privileged information & \citet{vapnik2009new} \\
ST & single-task training & \\
MT & multi-task training & \\
$\Delta$Pos & Delta position, i.e. outputting change in position from a reference position & \\
$\mathcal{L}$ & loss & \\
$\mathbf{y} \in \mathbb{R}^{20}$ & 20-DoF finger joint angles & \\ 
$\mathbf{y}' \in \mathbb{R}^{20}$ & temporal derivative of joint angles & \\ 
$\mathbf{x} \in \mathbb{R}^{T \times 16}$ & input sEMG & \\ 
$\mathbf{o} \in \mathbb{R}^{20}$ & Scaled decoder module output & \\
$\tilde{\mathbf{o}} \in \mathbb{R}^{20}$ & Second scaled decoder module output, only used for the first 250~ms of velocity models & \\
$p_g$ & the probability of using the generic mapping in a McLayer & \\
FK & forward kinematics & \\
MAE & mean absolute error & \\
AE & angular error (degrees), usually averaged across 20 DoF joints & \\
LD & landmark distance (mm), usually averaged across 17 landmark locations & \\
FB & output feedback. $-$FB: without output feedback & \\
CNN & convolutional neural network & \\
LSTM & long short-term memory & \\
GRU & gated recurrent unit \\
MLP & multi-layer perceptron & \\
TDS & Time-Depth Separable Convolution & \citet{hannun2019sequence} \\
FiLM & Feature-wise Linear Modulation & \citet{perez2018film} \\
TFiLM & Temporal Feature-wise Linear Modulation & \citet{birnbaum2019temporal} \\
FLOPs & FLoating point OPerations \\
S4D & Structured State Space sequence diagonal model & \citet{gu2022parameterization} \\
\end{tabular*}
\end{table*}

\begin{figure}[h!]
  \centering
  \includegraphics[width=\textwidth]{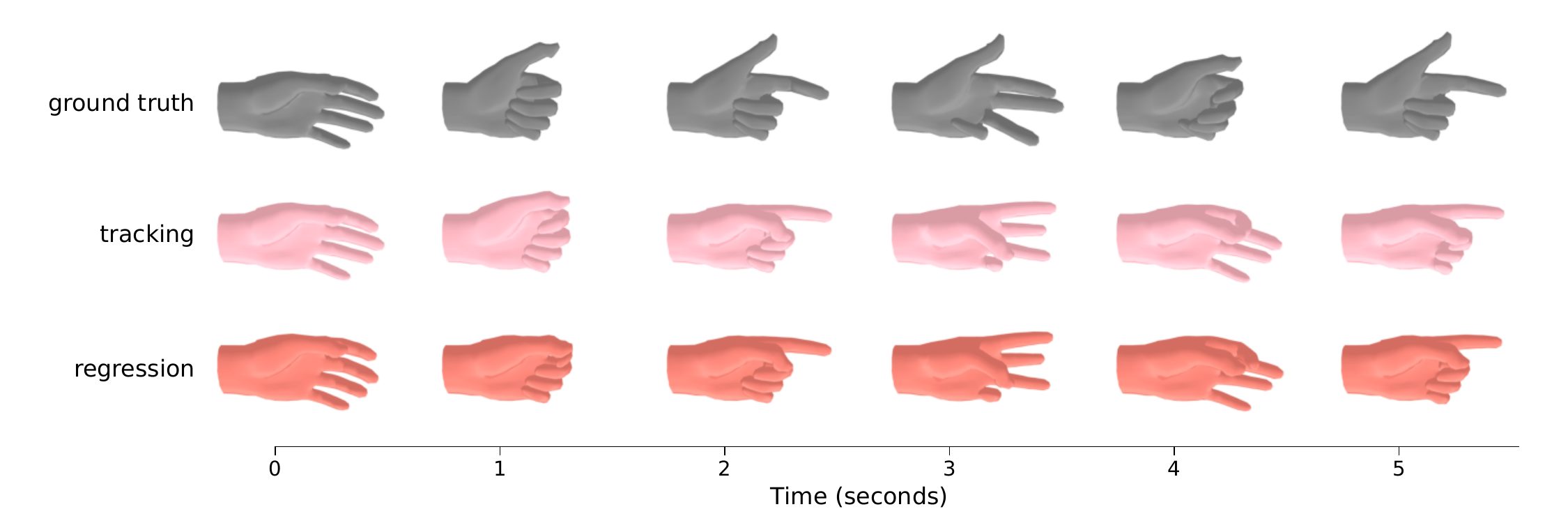}
  \caption{Example hand for tracking and regression for a PI-EMG-U checkpoint for the held-out Counting1 stage, which consists of ``Fingers counting up and down (5)''.
  Data was taken from a window without inverse kinematics failures from an arbitrary test file from an unseen user.}
  \label{fig:example_hands}
\end{figure}

\begin{figure}[h!]
  \centering
  \includegraphics[width=\textwidth]{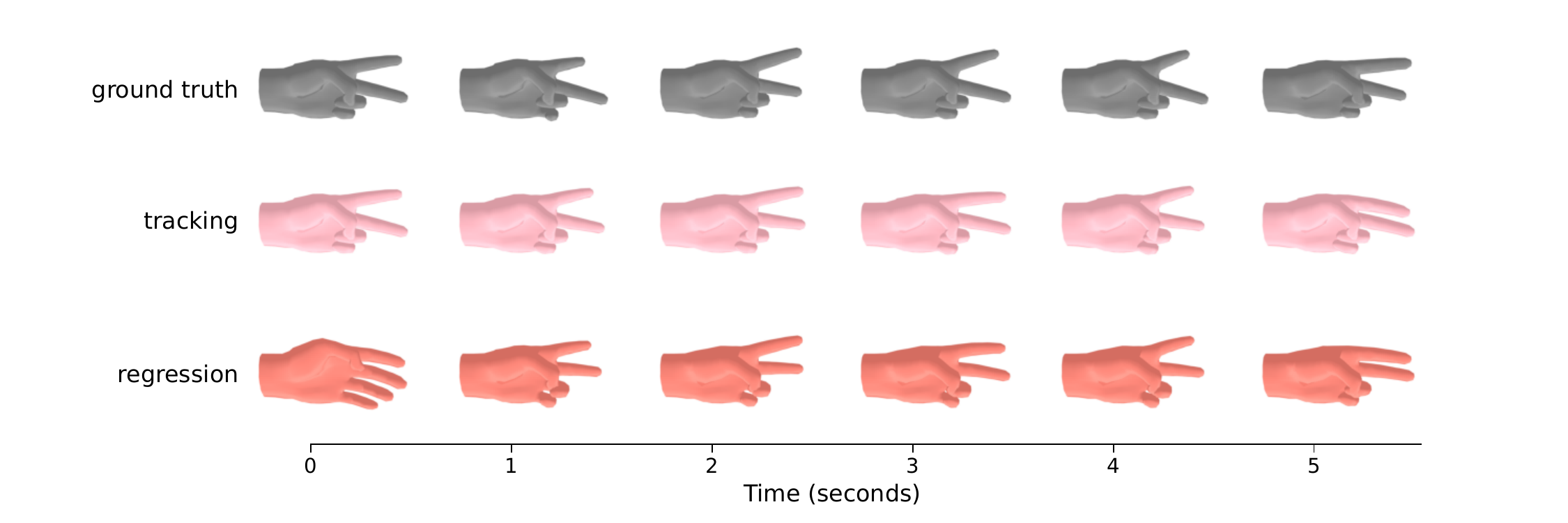}
  \caption{Example hand for tracking and regression for a PI-EMG-U checkpoint for the held-out Gesture3 stage, which consists of ``Extend thumb and pinky, curl middle fingers'', ``Vulcan salute'', and ``Peace sign''.
  Data was taken from a window without inverse kinematics failures from an arbitrary test file from an unseen user.}
  \label{fig:example_hands_peace}
\end{figure}

\begin{figure}[h!]
  \centering
  \includegraphics[width=\textwidth]{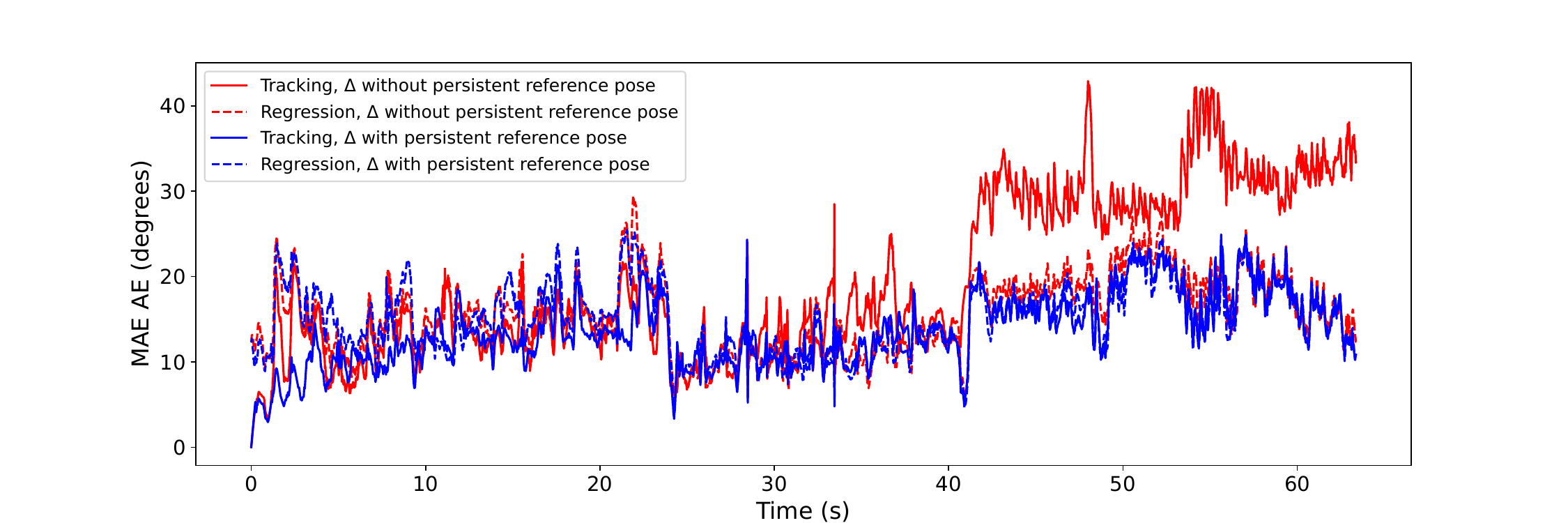}
  \caption{Example trajectory for PI-EMG-U decoders with and without persistent reference pose inputs.
  Despite achieving similar performance on 5~s windows (the \textit{emg2pose} default), predictions for PI-EMG-U begin to drift after 20--40~s if the reference position is not persistently input during tracking.
  We also show aggregated angular decoding errors across time (Figure \ref{fig:long_ae}).
  }
  \label{fig:long_decoding}
\end{figure}

\begin{figure}[h!]
  \centering
  \includegraphics[width=\textwidth]{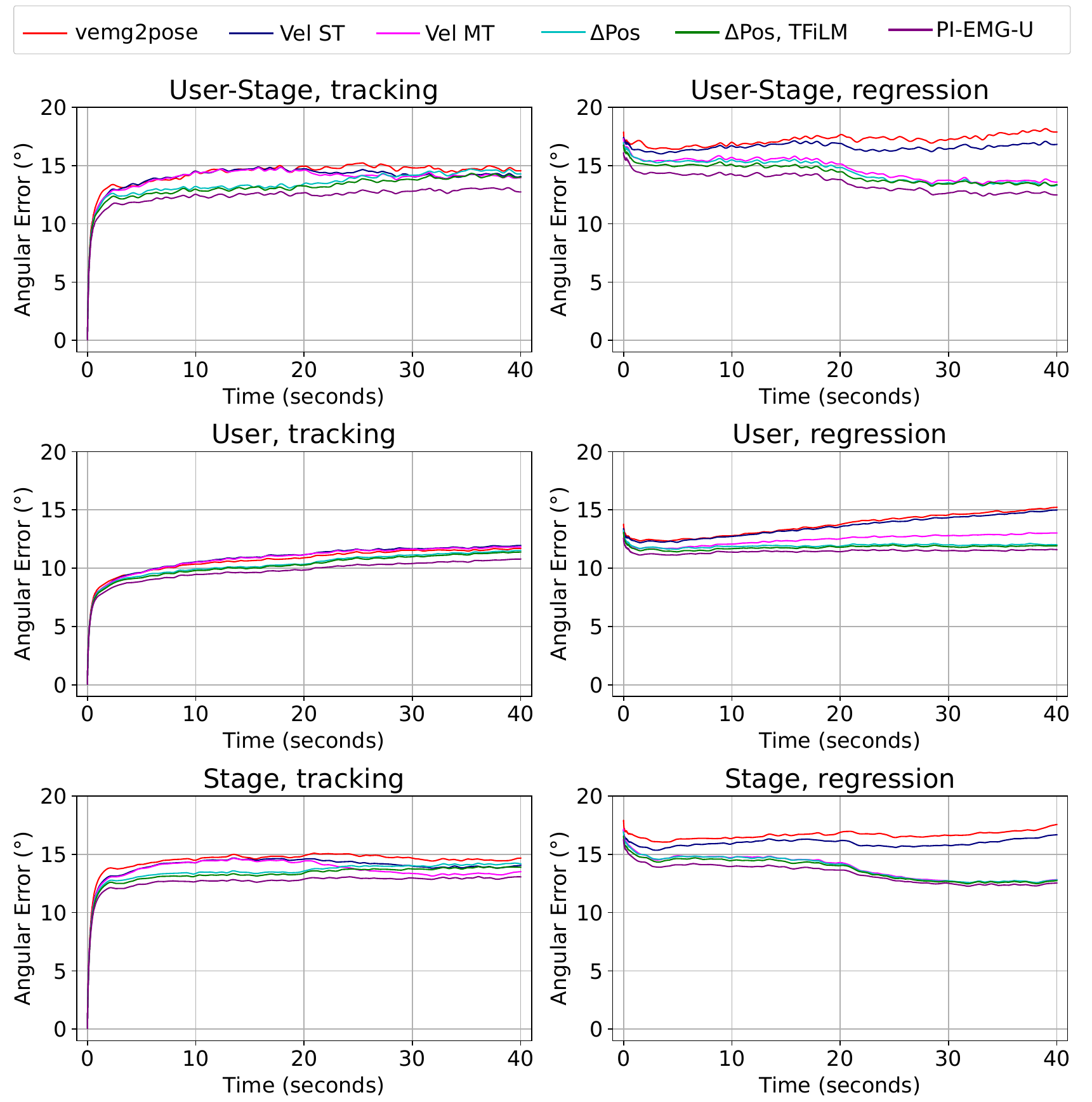}
  \caption{
  MAE angular error ($^\circ$) across time since the start of decoding (time = 0).
  We extracted one window from each recording file (one or two files per ``session'' corresponding to one or both hands).
  We chose a time horizon of 40~s because 99.8\% of files were at least 40~s in length, whereas only 75.4\% and 34.6\% were at least 50~s or 60~s, respectively.
  Metrics were averaged across valid time steps only (time steps without inverse kinematics failures).
  Lines were smoothed with a centered rectangular kernel with width 1~s for increased visual clarity; the first 1~s was linearly interpolated between raw and smoothed values in order to preserve each plot's shape during that time segment.
  Vel models include feedback (i.e. are not feedback ablated).
  For this figure only, $\Delta$Pos has persistent reference pose inputs, as do $\Delta$Pos, TFiLM and PI-EMG-U.
  We use \citeauthor{salter2024emg2pose}'s released checkpoints for vemg2pose average across 3 seeds for the other models.
  }
  \label{fig:long_ae}
\end{figure}

\begin{table*}[ht]
\centering
\caption{
Angular error (AE, $^\circ$) and landmark distance (LD, mm), aggregated across 40~s windows over 3 seeds (Figure \ref{fig:long_ae}).
For vemg2pose \citep{salter2024emg2pose}, we use their single released seed.
}
\label{tab:long_windows}
\begin{tabular*}{\textwidth}{@{\extracolsep{\fill}}l c c c c c c}
\toprule
& \multicolumn{2}{c}{User-Stage} & \multicolumn{2}{c}{User} & \multicolumn{2}{c}{Stage} \\
\cmidrule(lr){2-3} \cmidrule(lr){4-5} \cmidrule(lr){6-7}
Model & AE ($^\circ$) & LD (mm) & AE ($^\circ$) & LD (mm) & AE ($^\circ$) & LD (mm) \\
\midrule

\multicolumn{7}{c}{\textbf{\textit{Tracking}}} \\
vemg2pose & 14.34 & 19.78 & 10.71 & 13.66 & 14.48 & 19.32 \\
Vel ST & 14.06 & 19.32 & 10.89 & 14.01 & 14.01 & 18.71 \\
Vel MT & 13.96 & 18.83 & 10.84 & 13.69 & 13.70 & 17.92 \\
$\Delta$Pos & 13.46 & 18.66 & 10.33 & 13.45 & 13.53 & 18.00 \\
$\Delta$Pos, TFiLM & 13.17 & 18.24 & 10.22 & 13.23 & 13.29 & 17.63 \\
PI-EMG-U & \textbf{12.42} & \textbf{17.09} & \textbf{9.77} & \textbf{12.52} & \textbf{12.67} & \textbf{16.76} \\

\midrule 

\multicolumn{7}{c}{\textbf{\textit{Regression}}} \\
vemg2pose & 17.20 & 22.39 & 13.73 & 16.74 & 16.64 & 21.53 \\
Vel ST & 16.57 & 21.21 & 13.56 & 15.90 & 15.96 & 19.79 \\
Vel MT & 14.72 & 19.51 & 12.45 & 15.13 & 13.84 & 17.97 \\
$\Delta$Pos & 14.51 & 19.36 & 11.93 & 14.61 & 13.82 & 17.91 \\
$\Delta$Pos, TFiLM & 14.28 & 18.99 & 11.77 & 14.35 & 13.68 & 17.66 \\
PI-EMG-U & \textbf{13.53} & \textbf{17.80} & \textbf{11.44} & \textbf{13.86} & \textbf{13.33} & \textbf{17.07} \\

\bottomrule
\end{tabular*}
\end{table*}

\subsection{McLayers reduce user-specific representations in the generic backbone}
\label{app:user_identity_representations}

We hypothesize that McLayers accommodate user-specific variation in dedicated
parameters, allowing the generic backbone to focus on features shared across
users. We examine whether the learned representations are consistent with
this division by asking how readily user identity can be decoded under generic
and personalized inference, relative to a model trained without McLayers.

\begin{figure}[htbp]
    \centering
    \includegraphics[width=\linewidth]{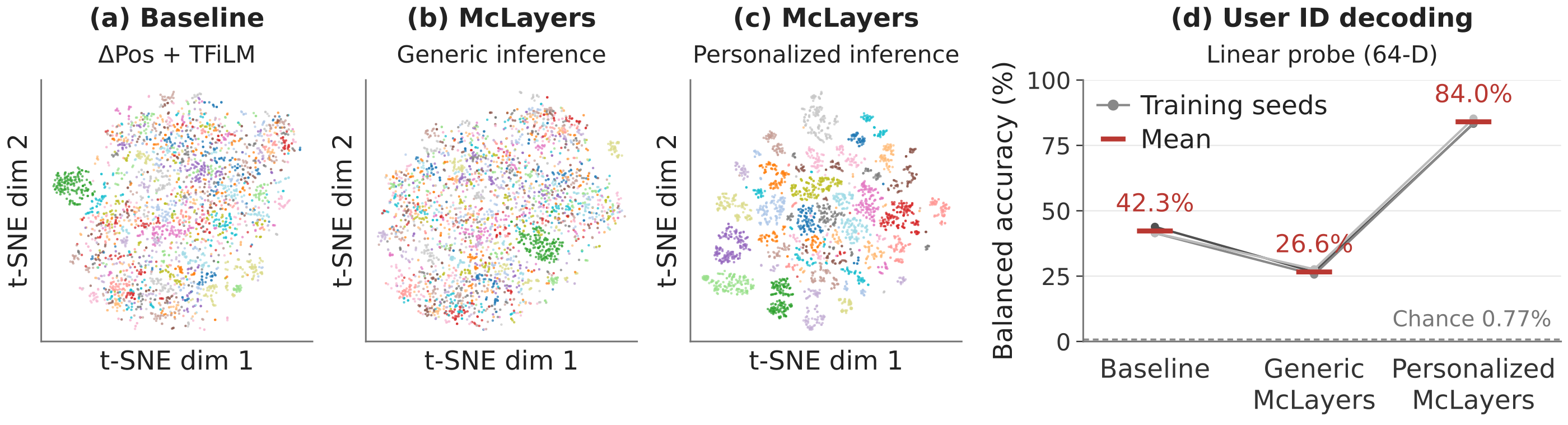}
    \caption[User identity decodability in encoder representations]{
    \textbf{User identity decodability in generic and personalized encoder representations.}
    We compare otherwise matched $\Delta$Pos + TFiLM models without McLayers
    (a) and with McLayers under generic (b) and personalized (c) inference.
    Generic inference uses the learned default mappings; personalized inference
    uses the known user and hand-side identity to select both the input and
    output mappings. The latter two conditions share the same checkpoints and
    backbone weights. Features are frozen 64-dimensional encoder outputs,
    after the output McLayer when present and before decoder processing.
}
    \label{fig:encoder_user_identity}
\end{figure}

We use data from 130 training-seen users performing two movement stages held
out from model training, with both hands and two recording sessions per user.
All conditions use identical input windows and sampled time points, balanced
across users, sessions, stages, and hands.
Figure~\ref{fig:encoder_user_identity}(a--c) shows independent t-SNE projections
of the same observations from a subset of 20 users, with consistent user
colors across panels.

We quantify user ID decodability using a regularized multinomial
logistic-regression probe on the original 64-dimensional features of all 130
users. The probe is trained on one session per user and tested on the other,
then the sessions are exchanged. Standardization and regularization selection
use only the training data, with grouped cross-validation keeping recordings
and paired hands together. Figure~\ref{fig:encoder_user_identity}(d) reports
balanced accuracy over the held-out predictions, measuring user ID
decodability across recording sessions.

User ID decoding accuracy falls from 42.3\% for the baseline to 26.6\% under generic
McLayer inference, and rises to 84.0\% when the personalized mappings are
activated (Figure~\ref{fig:encoder_user_identity}(d)). The personalized path
receives known user IDs, so its higher accuracy reflects the effect of
that conditioning on the representation. Together, these results are
consistent with McLayers providing user-specific representational capacity
during training, reducing the burden on the generic backbone to encode
user-dependent variation and preserving capacity for features shared across
users. The analysis measures linear user ID decodability and supports this
capacity interpretation indirectly.

\subsection{Evaluation} \label{app:evaluation}
We use the same data splits as those provided by \citet{salter2024emg2pose}.
15 users are held-out as a validation set, and 20 users are held-out for testing.
Additionally, 23 stages (gesture sequences, with each containing multiple gestures) were used for training, with 6 withheld for testing.
Relative reductions in error of model B relative to model A are defined as as $1 -$ error$_\text{B}$/error$_\text{A}$.

\hypertarget{stage_eval}{\hyperlink{results_table}{$^\dagger$}} \citeauthor{salter2024emg2pose}'s \href{https://github.com/facebookresearch/emg2pose/blob/5f6f62b1a0a08426adffe55900842e75a8adb38c/emg2pose/test_analysis.py#L132}{code} differs slightly from their description of statistical analysis, and is therefore ambiguous.
As a result, some values in our tables are lower than those in their manuscript because we recalculated metrics according to the manuscript's description.
The ambiguity lies in whether metrics should be averaged across windows within each stage before averaging across stages, or whether windows should be pooled across all stages and directly averaged, when calculating results for Stage generalization.
For this work, following their description, we follow the latter, and averaged metrics equally across windows within each of 198 user-generalization pairs (20 User-Stage, 20 User, and 158 Stage).

We averaged metrics across seeds within each user-generalization pair, then report the mean and standard deviation across users.
Where reported, statistical comparisons use paired Wilcoxon signed-rank tests on user-level scores after averaging across seeds ($n=20$ for User and User-Stage; $n=158$ for Stage).
Training for Pos and Vel models used 9 seeds each, and $\Delta$Pos models used 3 seeds each due to computational constraints.
Metrics for each window were averaged across its corresponding timesteps.
We also recomputed metrics for \citet{salter2024emg2pose} with this method using their provided model checkpoints.

\hypertarget{emg2qwerty_eval}{\hyperlink{emg2qwerty_table}{*}} For \textit{emg2qwerty} models, S4D-large+S, S4D-large+U+S, and S4D-large+U were trained with 4 seeds each.
\citet{ortone2026efficient} trained their models with 4 seeds each.
\citet{wang2026semg} trained 3 seeds each, but do not report standard deviations across seeds.
We train 3 seeds for CNN-Conformer +U.
For each predicted–target sequence pair, the character error rate (CER) is their Levenshtein distance divided by the length of the target sequence.
For matched evaluation to \citeauthor{sivakumar2024emg2qwerty}'s, the released checkpoint from \citet{ortone2026efficient} achieves CERs of $42.2$ and $35.0$ for greedy and 6-gram beam search decoding, respectively.
\citeauthor{sivakumar2024emg2qwerty}'s evaluation averages CERs across sessions (n = 2 sessions per user $\times$ 8 test users).

Distilled Transformer tiny was evaluated on 5-second windows (900~ms prior context, 4~s evaluation, and 100~ms future context) whereas \citeauthor{ortone2026efficient}'s S4D was evaluated on 81-second sequences.
All other models, including ours, evaluate each session as a single sequence (2 test sessions for each of 8 held-out users).
S4D-large +U achieves a greedy CER of $36.9 \pm 0.6$ and a 6-gram CER of $27.8 \pm 0.3$ for 80-second sequences.
For greedy decoding of 5-second windows, S4D-large +clip +U achieves a CER of 39.1\% , while CNN-Conformer +U achieves a CER of 29.3\%.

\subsection{emg2pose architecture} \label{emg2pose_architecture}

\begin{table*}[h]
\centering
\caption{Architecture of Pos, Vel, and \dpos{} models, similar to \citet{salter2024emg2pose}.
Indented entries are part of their respective parent module, with entries at the same level applied in series.
}
\label{tab:emg2pose_architecture}
\begin{tabular*}{\textwidth}{@{\extracolsep{\fill}}llll}
\toprule
Layer & Output channels & Kernel size & Stride \\
\toprule
sEMG & 16 & --- & 2000~Hz \\
Conv1dBlock & 256 & 11 & 5 \\
Conv1dBlock & 256 & 5 & 2\\
TDSStage \\
\quad Conv1dBlock & 256 & 17 & 4 \\
\quad TDSConvEncoder \\
\quad \quad TDSConv2dBlock & $16 \times 16$ & (1, 9) & (1, 1) \\
\quad \quad TDSFullyConnectedBlock & 256 & --- & --- \\
\quad \quad TDSConv2dBlock & $16 \times 16$ & (1, 9) & (1, 1) \\
\quad \quad TDSFullyConnectedBlock & 256 & --- & --- \\
TDSStage \\
\quad Conv1dBlock & 256 & 9 & 2 \\
\quad TDSConvEncoder \\
\quad \quad TDSConv2dBlock & $16 \times 16, W=16$ & (1, 5) & (1, 1) \\
\quad \quad TDSFullyConnectedBlock & 256 & --- & --- \\
\quad \quad TDSConv2dBlock & $16 \times 16, W = 16$ & (1, 5) & (1, 1) \\
\quad \quad TDSFullyConnectedBlock & 256 & --- & --- \\
\quad Linear & 64 & --- & --- \\
Linear upsample & --- & 0.5 & --- \\
SequentialLSTM \\
\quad LSTM Layer & 512 & --- & ---   \\
\quad LSTM Layer & 512 & --- & ---   \\
\quad LeakyReLU & --- & --- & --- \\
\quad Linear & 20 (40 for Vel) & --- & ---   \\

\end{tabular*}
\end{table*}

The sEMG wristband (sEMG-RD) used in the dataset has 16 bipolar channels approximately evenly spaced around the wrist \citep{kaifosh2025generic}.
Following \citet{salter2024emg2pose}, we apply rotation augmentation, with channels circularly shifted to the left or to the right by one index with a probability of $\nicefrac{1}{3}$ each.
Models were trained with an effective batch size of 256 and input windows of 2.895~s (5,790 sEMG time steps = 1,790 sEMG time steps causal context + 4,000 sEMG time steps prediction).
Models were evaluated on input windows of 5.895~s, including the same causal context length.

Following \citeauthor{salter2024emg2pose}, we randomly offset the starting time step of each training window (i.e. sample window), which is called ``jitter'' in the source code.
To do so, we first designate an anchor start time step for each sample index in the dataset, with neighboring anchor start time steps separated by the window length (5790 time steps).
During training, we randomly offset (uniform sampling) the start time step of each sample window relative to the anchor start time step by up to 5790 time steps in the future, while ensuring that there are no inverse kinematics failures in the new time frame.
This means that the data corresponding to a particular sample index in the training dataset spans up to 2 * 5790 time steps.
When routing to sample McLayers, the feature transformation is broadcast across all time steps in each window regardless of the sampled offset, and the so-called sample index has a one-to-one mapping with the anchor start time steps.

For convenience, we use the layer names from \citeauthor{salter2024emg2pose}'s \href{https://github.com/facebookresearch/emg2pose/tree/main}{code}.
Each Conv1dBlock consists of a 1d convolution, ReLU activation, unused dropout ($p_{\mathrm{dropout}} = 0$), and LayerNorm applied on convolutional channels.
Each TDSStage consists of a Conv1dBlock, a TDSConvEncoder, and an optional Linear output layer \citep{hannun2019sequence}.
The TDSConvEncoder consists of a TDSConv2dBlock, which first reshapes inputs from shape $(C_{\mathrm{in}}, T_{\mathrm{in}})$ to $(C_{\mathrm{in}}/W, W, T_{\mathrm{in}})$, applies a 2D convolution with kernel size $(1, K)$, then reshapes the output to $(C_{\mathrm{out}}, T_\mathrm{out})$, for channels $C$, width hyperparameter $W$, number of time steps $T$, and kernel width $K$.
The TDSFullyConnectedBlock is an MLP with a hidden dimension of 256, ReLU activation, and LayerNorm.

\subsection{PI-EMG architecture} \label{modified_emg2pose_architecture}
The PI-EMG architecture is shown in Table \ref{tab:modified_emg2pose_architecture}, while novel layers are explained in the Methods.

\begin{table*}[h]
\centering
\caption{Modified architecture of \dpos{} model for PI-EMG.
We only insert layers into the \dpos{} model (Table \ref{tab:emg2pose_architecture}), without modifying individual layers from the base architecture, except for certain control experiments.
}
\label{tab:modified_emg2pose_architecture}
\begin{tabular*}{\textwidth}{@{\extracolsep{\fill}}llll}
\toprule
Layer & Output channels & Kernel size & Stride \\
\toprule
sEMG & 16 & --- & 2000~Hz \\
User-side McLayer & 16 & --- & --- \\
Conv1dBlock & 256 & 11 & 5 \\
Causal TFiLM & 256 & 8 & 1 = 8/8 \\
Conv1dBlock & 256 & 5 & 2\\
Causal TFiLM & 256 & 8 & 1 = 4/4 \\
TDSStage & 256 & 81 & 4\\
TDSStage & 64 & 25 & 2 \\
User-side McLayer & 64 & --- & ---\\
Sample McLayer (diagonal weights) & 64 & --- & ---\\
Linear upsample & --- & 0.5 & --- \\
SequentialLSTM & 20 & --- & ---\\

\end{tabular*}
\end{table*}

\subsection{Optimizing emg2pose hyperparameters} \label{app:emg2pose_hyperparameters}

\begin{figure}[h!]
  \centering
  \includegraphics[width=\textwidth]{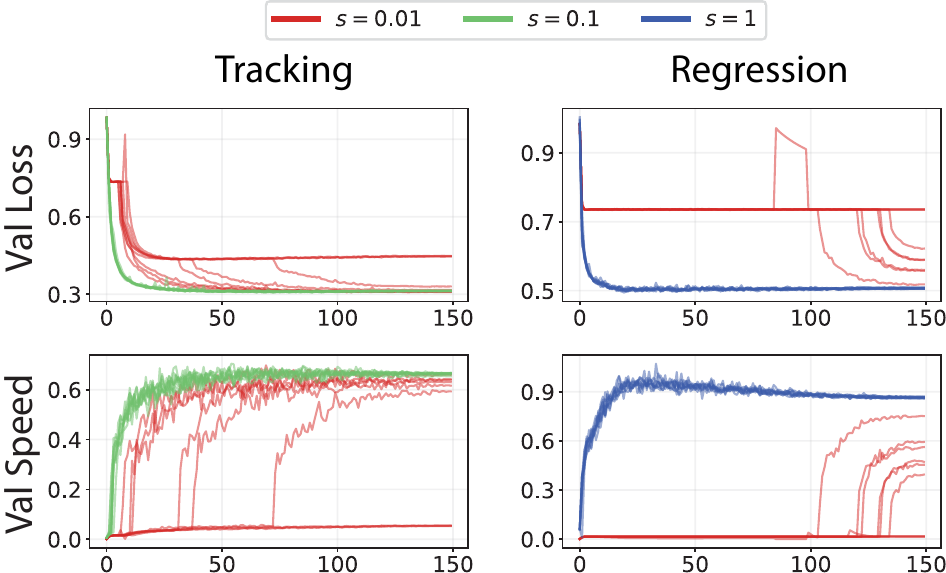}
  \caption{\textbf{Validation trajectories reveal that inappropriate output scaling can trap position decoding models in low-movement solutions.}
  Validation loss (top) and mean predicted speed (bottom) across epochs for position decoding models trained on Tracking (left) and Regression (right) with different decoder output scalars $s$. Thin lines show individual seeds. With the default scalar used by \citet{salter2024emg2pose} ($s=0.01$; red), training is often unstable and frequently converges to low-movement solutions, reflected in persistently low predicted speed. Increasing the scalar yields stable convergence for Tracking at $s=0.1$ and for Regression at $s=1$, indicating that position decoding performance is highly sensitive to output scaling.}
  \label{fig:val_loss_curves}
\end{figure}

Previously, \citet{salter2024emg2pose} reported that velocity decoding outperformed position decoding on the tracking task. 
However, two aspects of their implementation indicate that the position-decoding model emg2pose was trained in an unstable regime.
First, they selected an MLP for position decoding but an LSTM for velocity decoding.
Second, their reported position-decoding tracking accuracy is very close to a trivial Static baseline that simply holds the ground truth initial pose throughout the window (Table \ref{tab:tracking_regression_feedback_ablation_results_full}).

We trained multiple seeds of single-task Pos models, which have an LSTM decoder module, using AdamW and \citeauthor{sivakumar2024emg2qwerty}'s learning rate schedule (\ref{emg2pose_training}).
Although some seeds converged when using the default decoder output scalar $s = 0.01$, many collapsed to low-movement solutions (Figure \ref{fig:val_loss_curves}, red lines).
Increasing this scalar to $s = 0.1$ for tracking and $s = 1$ for regression produced consistent non-trivial learning, and allowed position decoding models to achieve competitive results (Table \ref{tab:tracking_regression_feedback_ablation_results}, Pos ST, Pos MT).

\subsection{Other hyperparameters} \label{app:other_hyperparameters}

We found that the multi-task loss weights $\lambda_{\mathrm{tracking}} = 0.875$ and $\lambda_{\mathrm{regression}} = 0.125$ consistently outperformed $\lambda_{\mathrm{tracking}} = 0.75$ and $\lambda_{\mathrm{regression}} = 0.25$ during validation.
This places a relative importance of 7:1 for tracking vs. regression, such that tracking dominates the total training loss.
We evaluated with separate tracking and regression checkpoints based on the respective validation losses on the 15 held-out validation users.

Feature upsampling from 25~Hz to 50~Hz was performed identically to \citet{salter2024emg2pose}, namely using PyTorch's interpolation function \texttt{torch.nn.functional.interpolate(pred, size=n\_time, mode="linear")}.
This ensures that additional latency never exceeds 1 feature frame (40~ms), which was verified using causality testing via backpropagation.

We use gradient clipping with a threshold of 1.0 for all models.

We list the LSTM scale hyperparameter values for Tables \ref{tab:tracking_regression_feedback_ablation_results} and \ref{tab:tracking_regression_feedback_ablation_results_full} in Table \ref{tab:emg2pose_hyperparameters}.

\begin{table*}[h!]
\centering
\caption{Hyperparameters of Pos, Vel, and $\Delta$Pos models with an LSTM decoder module (Tables \ref{tab:tracking_regression_feedback_ablation_results}, \ref{tab:tracking_regression_feedback_ablation_results_full}).
We remark that the LSTM scale could instead be learnable, thus reducing sensitivity of results to this hyperparameter, though we do not show it here.
}
\label{tab:emg2pose_hyperparameters}
\begin{tabular*}{\textwidth}{@{\extracolsep{\fill}}lllll}
\toprule
Model & task & LSTM scale \\
\toprule
Pos ST & tracking & 0.1 \\
Pos ST & regression & 1.0 \\
Pos MT & tracking, regression & 0.1\\
Pos MT $-$FB & tracking, regression & 0.1 \\
Vel ST & tracking & 0.01 \\
Vel ST & regression & 1.0 \\
Vel MT & tracking & 0.01 \\
Vel MT & regression & 1.0 \\
Vel MT $-$FB & tracking, regression & 0.01 \\
$\Delta$Pos (all variations) & tracking, regression & 0.1 \\
PI-EMG (all variations) & tracking, regression & 0.1 \\

\end{tabular*}
\end{table*}

\subsection{Multi-task training with matched computation budgets}
We additionally trained a version of Pos MT -FB where the initial position was randomly sampled to be provided (probability 87.5\%) or omitted (probability 12.5\%), such that probabilities matched the multi-task loss weights.
 n this setup, the computation budget matches that of the single-task training runs.
This produced comparable error rates to its baseline (Table \ref{tab:matched_computation}).

\begin{table*}[ht]
\centering
\caption{
Angular error (AE, $^\circ$) and landmark distance (LD, mm) for two training configurations, where the losses for both tasks are computed for every sample (Pos MT $-$FB), or where instead the task performed is sampled independently for each sample within a training batch such that the computation budget matches that of the single-task training runs (+MT-sampled).
}
\label{tab:matched_computation}
\begin{tabular*}{\textwidth}{@{\extracolsep{\fill}}l c c c c c c}
\toprule
& \multicolumn{2}{c}{User-Stage} & \multicolumn{2}{c}{User} & \multicolumn{2}{c}{Stage} \\
\cmidrule(lr){2-3} \cmidrule(lr){4-5} \cmidrule(lr){6-7}
Model & AE ($^\circ$) & LD (mm) & AE ($^\circ$) & LD (mm) & AE ($^\circ$) & LD (mm) \\
\midrule

\multicolumn{7}{c}{\textbf{\textit{Tracking}}} \\
Pos MT $-$FB & $10.26{\scriptscriptstyle\,\pm\,0.98}$ & $14.21{\scriptscriptstyle\,\pm\,1.38}$ & $7.34{\scriptscriptstyle\,\pm\,0.90}$ & $9.66{\scriptscriptstyle\,\pm\,1.45}$ & $10.28{\scriptscriptstyle\,\pm\,1.35}$ & $13.82{\scriptscriptstyle\,\pm\,1.73}$ \\
\hspace{4pt} +MT-sampled & $10.26{\scriptscriptstyle\,\pm\,0.96}$ & $14.19{\scriptscriptstyle\,\pm\,1.36}$ & $7.36{\scriptscriptstyle\,\pm\,0.91}$ & $9.67{\scriptscriptstyle\,\pm\,1.47}$ & $10.23{\scriptscriptstyle\,\pm\,1.33}$ & $13.79{\scriptscriptstyle\,\pm\,1.69}$ \\
\midrule 

\multicolumn{7}{c}{\textbf{\textit{Regression}}} \\
Pos MT $-$FB & $14.47{\scriptscriptstyle\,\pm\,1.25}$ & $19.69{\scriptscriptstyle\,\pm\,1.87}$ & $11.51{\scriptscriptstyle\,\pm\,1.19}$ & $14.66{\scriptscriptstyle\,\pm\,1.63}$ & $14.02{\scriptscriptstyle\,\pm\,1.61}$ & $18.64{\scriptscriptstyle\,\pm\,2.16}$ \\
\hspace{4pt} +MT-sampled & $14.47{\scriptscriptstyle\,\pm\,1.18}$ & $19.68{\scriptscriptstyle\,\pm\,1.75}$ & $11.47{\scriptscriptstyle\,\pm\,1.20}$ & $14.57{\scriptscriptstyle\,\pm\,1.65}$ & $14.04{\scriptscriptstyle\,\pm\,1.63}$ & $18.70{\scriptscriptstyle\,\pm\,2.16}$ \\
\bottomrule
\end{tabular*}
\end{table*}

\subsection{Comparison to existing methods} \label{app:existing_methods}
\subsubsection{TRAM}
Following \citet{collier2022transfer}, we apply the one-step TRAM method, which uses a shared feature extractor $\phi$.
For this feature extractor we choose the TDS network with TFiLM layers, i.e. the same as PI-EMG models.
For the PI-path feature extractor $\psi$, which appears directly after $\phi$ in the network, we implement three variants: 1) an affine layer per user-side pair, similar to user McLayers, 2) a 512-dimension 1-layer MLP, and 3) an affine layer.
For variants 2 and 3, we concatenate a 64-dimension user-side embedding, shared across time, to the shared feature extractor's 64 features.
For all variants, the number of output features of $\psi$ is 64.
We use separate but architecturally identical decoder modules for the non-PI and PI paths.
We report the results of the three variants in Table \ref{tab:tram_table}.
Please note that due to the stop gradient operation, the relative loss weighting between PI and no-PI outputs has little to no effect, thus we do not sweep over this hyperparameter.

We find that variant 3, the affine PI-path feature extractor $\psi$, does improve upon its baseline $\Delta$Pos, TFiLM, but not as much as user McLayers.
This may suggest that jointly learning non-PI and PI paths, as in McLayers, may have advantages over TRAM, which learns the PI path independently of the non-PI path.
In our implementation, TRAM also requires increased computation since the decoder module is duplicated, and cannot accommodate the introduction of PI at earlier layers.

\begin{table*}[ht]
\centering
\caption{
Angular error (AE, $^\circ$) and landmark distance (LD, mm) for $\Delta$Pos TFiLM variants with persistent reference pose inputs. $\Delta$Pos TFiLM and PI-EMG-U have 3 seeds, while other rows have 1 seed.
+TRAM-U uses a unique affine layer per user-side pair for $\psi$, +TRAM-MLP concatenates a 64-dimension embedding for each user prior to a 512-dimension 1-layer MLP for $\psi$, and +TRAM-affine uses an affine layer in place of the MLP in TRAM-MLP.
+fU uses only 1 user McLayer after the CNN features, whereas PI-EMG-U also has a user McLayer applied to raw electrode inputs.
}
\label{tab:tram_table}
\begin{tabular*}{\textwidth}{@{\extracolsep{\fill}}l c c c c c c}
\toprule
& \multicolumn{2}{c}{User-Stage} & \multicolumn{2}{c}{User} & \multicolumn{2}{c}{Stage} \\
\cmidrule(lr){2-3} \cmidrule(lr){4-5} \cmidrule(lr){6-7}
Model & AE ($^\circ$) & LD (mm) & AE ($^\circ$) & LD (mm) & AE ($^\circ$) & LD (mm) \\
\midrule

\multicolumn{7}{c}{\textbf{\textit{Tracking}}} \\
$\Delta$Pos, TFiLM & $9.97{\scriptscriptstyle\,\pm\,1.00}$ & $13.77{\scriptscriptstyle\,\pm\,1.38}$ & $7.20{\scriptscriptstyle\,\pm\,0.92}$ & $9.45{\scriptscriptstyle\,\pm\,1.49}$ & $9.95{\scriptscriptstyle\,\pm\,1.34}$ & $13.32{\scriptscriptstyle\,\pm\,1.70}$ \\
\hspace{4pt} +TRAM-U & $10.06{\scriptscriptstyle\,\pm\,0.98}$ & $13.85{\scriptscriptstyle\,\pm\,1.31}$ & $7.23{\scriptscriptstyle\,\pm\,0.92}$ & $9.45{\scriptscriptstyle\,\pm\,1.44}$ & $10.11{\scriptscriptstyle\,\pm\,1.36}$ & $13.53{\scriptscriptstyle\,\pm\,1.76}$ \\
\hspace{4pt} +TRAM-MLP & $9.95{\scriptscriptstyle\,\pm\,1.01}$ & $13.76{\scriptscriptstyle\,\pm\,1.37}$ & $7.14{\scriptscriptstyle\,\pm\,0.90}$ & $9.35{\scriptscriptstyle\,\pm\,1.46}$ & $10.04{\scriptscriptstyle\,\pm\,1.36}$ & $13.49{\scriptscriptstyle\,\pm\,1.72}$ \\
\hspace{4pt} +TRAM-affine & $9.85{\scriptscriptstyle\,\pm\,0.97}$ & $13.60{\scriptscriptstyle\,\pm\,1.31}$ & $7.14{\scriptscriptstyle\,\pm\,0.91}$ & $9.36{\scriptscriptstyle\,\pm\,1.46}$ & $9.98{\scriptscriptstyle\,\pm\,1.35}$ & $13.37{\scriptscriptstyle\,\pm\,1.68}$ \\
\hspace{4pt} +fU & $9.57{\scriptscriptstyle\,\pm\,0.89}$ & $13.13{\scriptscriptstyle\,\pm\,1.35}$ & $6.99{\scriptscriptstyle\,\pm\,0.87}$ & $9.08{\scriptscriptstyle\,\pm\,1.41}$ & $9.56{\scriptscriptstyle\,\pm\,1.29}$ & $12.73{\scriptscriptstyle\,\pm\,1.67}$ \\
PI-EMG-U & $9.53{\scriptscriptstyle\,\pm\,0.90}$ & $13.07{\scriptscriptstyle\,\pm\,1.27}$ & $6.99{\scriptscriptstyle\,\pm\,0.86}$ & $9.10{\scriptscriptstyle\,\pm\,1.40}$ & $9.65{\scriptscriptstyle\,\pm\,1.30}$ & $12.86{\scriptscriptstyle\,\pm\,1.65}$ \\

\midrule 

\multicolumn{7}{c}{\textbf{\textit{Regression}}} \\
$\Delta$Pos, TFiLM & $14.29{\scriptscriptstyle\,\pm\,1.39}$ & $19.24{\scriptscriptstyle\,\pm\,2.05}$ & $11.38{\scriptscriptstyle\,\pm\,1.18}$ & $14.37{\scriptscriptstyle\,\pm\,1.58}$ & $13.69{\scriptscriptstyle\,\pm\,1.63}$ & $18.00{\scriptscriptstyle\,\pm\,2.15}$ \\
\hspace{4pt} +TRAM-U & $14.25{\scriptscriptstyle\,\pm\,1.31}$ & $19.31{\scriptscriptstyle\,\pm\,2.01}$ & $11.53{\scriptscriptstyle\,\pm\,1.04}$ & $14.73{\scriptscriptstyle\,\pm\,1.54}$ & $14.13{\scriptscriptstyle\,\pm\,1.68}$ & $18.75{\scriptscriptstyle\,\pm\,2.23}$ \\
\hspace{4pt} +TRAM-MLP & $14.26{\scriptscriptstyle\,\pm\,1.38}$ & $19.26{\scriptscriptstyle\,\pm\,2.02}$ & $11.42{\scriptscriptstyle\,\pm\,1.11}$ & $14.45{\scriptscriptstyle\,\pm\,1.48}$ & $13.96{\scriptscriptstyle\,\pm\,1.67}$ & $18.44{\scriptscriptstyle\,\pm\,2.20}$ \\
\hspace{4pt} +TRAM-affine & $14.09{\scriptscriptstyle\,\pm\,1.32}$ & $18.92{\scriptscriptstyle\,\pm\,1.99}$ & $11.40{\scriptscriptstyle\,\pm\,1.07}$ & $14.42{\scriptscriptstyle\,\pm\,1.50}$ & $13.78{\scriptscriptstyle\,\pm\,1.65}$ & $18.11{\scriptscriptstyle\,\pm\,2.14}$ \\
\hspace{4pt} +fU & $13.60{\scriptscriptstyle\,\pm\,1.26}$ & $18.08{\scriptscriptstyle\,\pm\,1.85}$ & $11.09{\scriptscriptstyle\,\pm\,1.16}$ & $13.90{\scriptscriptstyle\,\pm\,1.61}$ & $13.38{\scriptscriptstyle\,\pm\,1.60}$ & $17.39{\scriptscriptstyle\,\pm\,2.14}$ \\
PI-EMG-U & $13.49{\scriptscriptstyle\,\pm\,1.32}$ & $17.95{\scriptscriptstyle\,\pm\,1.88}$ & $11.03{\scriptscriptstyle\,\pm\,1.10}$ & $13.76{\scriptscriptstyle\,\pm\,1.48}$ & $13.28{\scriptscriptstyle\,\pm\,1.61}$ & $17.28{\scriptscriptstyle\,\pm\,2.10}$ \\

\bottomrule
\end{tabular*}
\end{table*}

\subsubsection{DResNet}

We tested DResNet \citep{ma2019reducing, ma2019depersonalized} parameter splitting for three variants: to all CNN feature extractor layers, to linear layers at the start and end of the CNN, or only at the end of the CNN.
The baseline model was $\Delta$Pos TFiLM.
The former two suffered from unstable training for domain classifier loss weight $\lambda = 10^{-3}$.
For the latter, we tested three domain classifier loss weights, $\lambda \in \{ 10^{-2}, 10^{-3}, 10^{-4} \}$, with one seed each, with no configuration showing improvement.
We report these results in Table \ref{tab:dresnet_table}.

Unfortunately, Ma et al. do not report the actual architectural details of their deep models.
We were also unable to find corresponding source code.
These discrepancies may suggest that improvements from using DResNet do not extrapolate to other applications of neural decoding that do not use hand-crafted features or that have deep architectures.

\begin{table*}[ht]
\centering
\caption{
Angular error (AE, $^\circ$) and landmark distance (LD, mm) for $\Delta$Pos TFiLM and DResNet variants with persistent reference pose inputs.
$\Delta$Pos TFiLM has 3 seeds, while other rows have 1 seed.
DResNet was only applied to an inserted $\mathbb{R}^{64} \rightarrow \mathbb{R}^{64}$ affine layer after the feature extractor, as variants affecting more layers failed to train stably.
$\lambda$ controls the domain classifier loss weight.
}
\label{tab:dresnet_table}
\begin{tabular*}{\textwidth}{@{\extracolsep{\fill}}l c c c c c c}
\toprule
& \multicolumn{2}{c}{User-Stage} & \multicolumn{2}{c}{User} & \multicolumn{2}{c}{Stage} \\
\cmidrule(lr){2-3} \cmidrule(lr){4-5} \cmidrule(lr){6-7}
Model & AE ($^\circ$) & LD (mm) & AE ($^\circ$) & LD (mm) & AE ($^\circ$) & LD (mm) \\
\midrule

\multicolumn{7}{c}{\textbf{\textit{Tracking}}} \\
$\Delta$Pos, TFiLM & $9.97{\scriptscriptstyle\,\pm\,1.00}$ & $13.77{\scriptscriptstyle\,\pm\,1.38}$ & $7.20{\scriptscriptstyle\,\pm\,0.92}$ & $9.45{\scriptscriptstyle\,\pm\,1.49}$ & $9.95{\scriptscriptstyle\,\pm\,1.34}$ & $13.32{\scriptscriptstyle\,\pm\,1.70}$ \\
\hspace{4pt} +DResNet \\
\hspace{8pt} $\lambda=10^{-2}$ & $11.38{\scriptscriptstyle\,\pm\,1.24}$ & $15.75{\scriptscriptstyle\,\pm\,2.05}$ & $8.49{\scriptscriptstyle\,\pm\,0.98}$ & $11.06{\scriptscriptstyle\,\pm\,1.58}$ & $12.19{\scriptscriptstyle\,\pm\,2.08}$ & $16.49{\scriptscriptstyle\,\pm\,2.52}$ \\
\hspace{8pt} $\lambda=10^{-3}$ & $11.22{\scriptscriptstyle\,\pm\,1.16}$ & $15.95{\scriptscriptstyle\,\pm\,1.70}$ & $7.88{\scriptscriptstyle\,\pm\,0.96}$ & $10.61{\scriptscriptstyle\,\pm\,1.64}$ & $11.88{\scriptscriptstyle\,\pm\,1.71}$ & $16.51{\scriptscriptstyle\,\pm\,2.16}$ \\
\hspace{8pt} $\lambda=10^{-4}$ & $10.91{\scriptscriptstyle\,\pm\,1.07}$ & $15.19{\scriptscriptstyle\,\pm\,1.64}$ & $7.96{\scriptscriptstyle\,\pm\,0.90}$ & $10.48{\scriptscriptstyle\,\pm\,1.55}$ & $11.61{\scriptscriptstyle\,\pm\,1.92}$ & $15.77{\scriptscriptstyle\,\pm\,2.32}$ \\

\midrule 

\multicolumn{7}{c}{\textbf{\textit{Regression}}} \\
$\Delta$Pos, TFiLM & $14.29{\scriptscriptstyle\,\pm\,1.39}$ & $19.24{\scriptscriptstyle\,\pm\,2.05}$ & $11.38{\scriptscriptstyle\,\pm\,1.18}$ & $14.37{\scriptscriptstyle\,\pm\,1.58}$ & $13.69{\scriptscriptstyle\,\pm\,1.63}$ & $18.00{\scriptscriptstyle\,\pm\,2.15}$ \\
\hspace{4pt} +DResNet \\
\hspace{8pt} $\lambda=10^{-2}$ & $14.67{\scriptscriptstyle\,\pm\,1.70}$ & $19.87{\scriptscriptstyle\,\pm\,2.58}$ & $11.93{\scriptscriptstyle\,\pm\,1.26}$ & $15.23{\scriptscriptstyle\,\pm\,1.72}$ & $15.47{\scriptscriptstyle\,\pm\,2.74}$ & $20.48{\scriptscriptstyle\,\pm\,3.21}$ \\
\hspace{8pt} $\lambda=10^{-3}$ & $15.10{\scriptscriptstyle\,\pm\,1.48}$ & $20.72{\scriptscriptstyle\,\pm\,2.32}$ & $11.95{\scriptscriptstyle\,\pm\,1.13}$ & $15.31{\scriptscriptstyle\,\pm\,1.62}$ & $15.81{\scriptscriptstyle\,\pm\,2.57}$ & $21.20{\scriptscriptstyle\,\pm\,3.03}$ \\
\hspace{8pt} $\lambda=10^{-4}$ & $15.00{\scriptscriptstyle\,\pm\,1.50}$ & $20.62{\scriptscriptstyle\,\pm\,2.25}$ & $12.00{\scriptscriptstyle\,\pm\,1.09}$ & $15.42{\scriptscriptstyle\,\pm\,1.62}$ & $15.74{\scriptscriptstyle\,\pm\,2.69}$ & $21.03{\scriptscriptstyle\,\pm\,3.09}$ \\

\bottomrule
\end{tabular*}
\end{table*}

\subsection{Controls with randomized metadata } \label{app:controls}

To better understand the effect of user ID and hand side metadata, we shuffled user-side pairs across samples, where each sample during training represents a 2.895 second window of data (5790 input time steps, 4000 output time steps).
Within each McLayer, all time steps within each window are routed identically. Routing for separate McLayers were sampled independently. The metadata shuffling ensures that the counts in each user-side pair remain constant, but the samples corresponding to each pair are reassigned. We also tested performance when the user-side metadata was randomly sampled (with replacement) from its distribution in the training set, with the pseudo-metadata resampled every batch, such that the groups are not static.

Interestingly, McLayers that use shuffled and randomized metadata both improve generalization over $\Delta$Pos, TFiLM, though less than using unaltered metadata conditioning (Table \ref{tab:randomized_metadata}).
We find that McLayers with randomized metadata significantly improved performance over the baseline, consistent with a regularization effect from random routing.
Beyond this, utilizing accurate user metadata significantly enhances these gains for all tasks and conditions except Stage Regression (seen users, unseen movements).
In particular, user conditioning significantly improved performance beyond that of randomized metadata for unseen users.
Please see Table \ref{tab:randomized_metadata_p_values} for statistical tests regarding these comparisons.

\begin{table*}[t!]
\caption{
Angular error (AE, $^\circ$) and landmark distance (LD, mm) when McLayers are used but user-side metadata is shuffled across sample windows (+shuffled user), sampled with replacement from the user-side metadata distribution (+random user), or used altering metadata (PI-EMG).
Entries with shuffled and random user metadata were trained with 1 seed, while other entries were trained with 3 seeds each.
}
\label{tab:randomized_metadata}
\begin{tabular*}{\textwidth}{@{\extracolsep{\fill}}l c c c c c c}
\toprule
& \multicolumn{2}{c}{User-Stage} & \multicolumn{2}{c}{User} & \multicolumn{2}{c}{Stage} \\
\cmidrule(lr){2-3} \cmidrule(lr){4-5} \cmidrule(lr){6-7}
Model & AE ($^\circ$) & LD (mm) & AE ($^\circ$) & LD (mm) & AE ($^\circ$) & LD (mm) \\
\midrule

\multicolumn{7}{c}{\textbf{\textit{Tracking}}} \\
$\Delta$Pos, TFiLM & $9.97{\scriptscriptstyle\,\pm\,1.00}$ & $13.77{\scriptscriptstyle\,\pm\,1.38}$ & $7.20{\scriptscriptstyle\,\pm\,0.92}$ & $9.45{\scriptscriptstyle\,\pm\,1.49}$ & $9.95{\scriptscriptstyle\,\pm\,1.34}$ & $13.32{\scriptscriptstyle\,\pm\,1.70}$ \\
\arrayrulecolor{lightgray}
\cmidrule(lr){1-7}
\arrayrulecolor{black}
PI-EMG-U & $9.53{\scriptscriptstyle\,\pm\,0.90}$ & $13.07{\scriptscriptstyle\,\pm\,1.27}$ & $6.99{\scriptscriptstyle\,\pm\,0.86}$ & $9.10{\scriptscriptstyle\,\pm\,1.40}$ & $9.65{\scriptscriptstyle\,\pm\,1.30}$ & $12.86{\scriptscriptstyle\,\pm\,1.65}$ \\
\hspace{4pt} +shuffled user & $9.87{\scriptscriptstyle\,\pm\,0.97}$ & $13.59{\scriptscriptstyle\,\pm\,1.36}$ & $7.17{\scriptscriptstyle\,\pm\,0.87}$ & $9.42{\scriptscriptstyle\,\pm\,1.41}$ & $9.97{\scriptscriptstyle\,\pm\,1.35}$ & $13.28{\scriptscriptstyle\,\pm\,1.68}$ \\
\hspace{4pt} +random user & $9.84{\scriptscriptstyle\,\pm\,0.94}$ & $13.59{\scriptscriptstyle\,\pm\,1.46}$ & $7.13{\scriptscriptstyle\,\pm\,0.88}$ & $9.38{\scriptscriptstyle\,\pm\,1.46}$ & $9.76{\scriptscriptstyle\,\pm\,1.31}$ & $13.06{\scriptscriptstyle\,\pm\,1.68}$ \\
PI-EMG-S & $9.68{\scriptscriptstyle\,\pm\,0.93}$ & $13.28{\scriptscriptstyle\,\pm\,1.32}$ & $7.02{\scriptscriptstyle\,\pm\,0.86}$ & $9.14{\scriptscriptstyle\,\pm\,1.41}$ & $9.61{\scriptscriptstyle\,\pm\,1.29}$ & $12.77{\scriptscriptstyle\,\pm\,1.65}$ \\
PI-EMG-US & $9.42{\scriptscriptstyle\,\pm\,0.90}$ & $12.83{\scriptscriptstyle\,\pm\,1.26}$ & $6.93{\scriptscriptstyle\,\pm\,0.84}$ & $8.99{\scriptscriptstyle\,\pm\,1.36}$ & $9.59{\scriptscriptstyle\,\pm\,1.30}$ & $12.71{\scriptscriptstyle\,\pm\,1.63}$ \\
\hspace{4pt} +shuffled user & $9.58{\scriptscriptstyle\,\pm\,0.91}$ & $13.11{\scriptscriptstyle\,\pm\,1.26}$ & $6.97{\scriptscriptstyle\,\pm\,0.85}$ & $9.07{\scriptscriptstyle\,\pm\,1.39}$ & $9.58{\scriptscriptstyle\,\pm\,1.31}$ & $12.74{\scriptscriptstyle\,\pm\,1.66}$ \\

\midrule 

\multicolumn{7}{c}{\textbf{\textit{Regression}}} \\

$\Delta$Pos, TFiLM & $14.29{\scriptscriptstyle\,\pm\,1.39}$ & $19.24{\scriptscriptstyle\,\pm\,2.05}$ & $11.38{\scriptscriptstyle\,\pm\,1.18}$ & $14.37{\scriptscriptstyle\,\pm\,1.58}$ & $13.69{\scriptscriptstyle\,\pm\,1.63}$ & $18.00{\scriptscriptstyle\,\pm\,2.15}$ \\
\arrayrulecolor{lightgray}
\cmidrule(lr){1-7}
\arrayrulecolor{black}
PI-EMG-U & $13.49{\scriptscriptstyle\,\pm\,1.32}$ & $17.95{\scriptscriptstyle\,\pm\,1.88}$ & $11.03{\scriptscriptstyle\,\pm\,1.10}$ & $13.76{\scriptscriptstyle\,\pm\,1.48}$ & $13.28{\scriptscriptstyle\,\pm\,1.61}$ & $17.28{\scriptscriptstyle\,\pm\,2.10}$ \\
\hspace{4pt} +shuffled user & $14.06{\scriptscriptstyle\,\pm\,1.39}$ & $18.93{\scriptscriptstyle\,\pm\,2.05}$ & $11.27{\scriptscriptstyle\,\pm\,1.14}$ & $14.18{\scriptscriptstyle\,\pm\,1.56}$ & $13.34{\scriptscriptstyle\,\pm\,1.62}$ & $17.43{\scriptscriptstyle\,\pm\,2.13}$ \\
\hspace{4pt} +random user & $13.84{\scriptscriptstyle\,\pm\,1.45}$ & $18.69{\scriptscriptstyle\,\pm\,2.16}$ & $11.28{\scriptscriptstyle\,\pm\,1.15}$ & $14.23{\scriptscriptstyle\,\pm\,1.61}$ & $13.14{\scriptscriptstyle\,\pm\,1.59}$ & $17.23{\scriptscriptstyle\,\pm\,2.16}$ \\
PI-EMG-S & $13.75{\scriptscriptstyle\,\pm\,1.36}$ & $18.41{\scriptscriptstyle\,\pm\,2.04}$ & $11.11{\scriptscriptstyle\,\pm\,1.15}$ & $13.93{\scriptscriptstyle\,\pm\,1.52}$ & $13.16{\scriptscriptstyle\,\pm\,1.57}$ & $17.12{\scriptscriptstyle\,\pm\,2.07}$ \\
PI-EMG-US & $13.54{\scriptscriptstyle\,\pm\,1.29}$ & $18.09{\scriptscriptstyle\,\pm\,1.93}$ & $11.01{\scriptscriptstyle\,\pm\,1.02}$ & $13.81{\scriptscriptstyle\,\pm\,1.37}$ & $13.51{\scriptscriptstyle\,\pm\,1.63}$ & $17.64{\scriptscriptstyle\,\pm\,2.10}$ \\
\hspace{4pt} +shuffled user & $13.73{\scriptscriptstyle\,\pm\,1.33}$ & $18.38{\scriptscriptstyle\,\pm\,2.00}$ & $11.09{\scriptscriptstyle\,\pm\,1.08}$ & $13.95{\scriptscriptstyle\,\pm\,1.53}$ & $13.31{\scriptscriptstyle\,\pm\,1.55}$ & $17.32{\scriptscriptstyle\,\pm\,2.05}$ \\

\bottomrule
\end{tabular*}
\end{table*}

\begin{table*}[t!]
\caption{
$p$-values comparing the angular error of models, including those with randomized metadata.
Statistical testing was performed using the one-sided Wilcoxon signed-rank test.
Angular error was averaged across seeds before significance testing.
$n$ = 20 for User-Stage and User, $n$ = 158 for Stage.
PI-EMG-U +shuffled user is shown as PI-EMG-shuffled-U, and PI-EMG-U +random user is shown as PI-EMG-random-U.
}
\label{tab:randomized_metadata_p_values}
\begin{tabular*}{\textwidth}{@{\extracolsep{\fill}}l c c c c c c}
\toprule
& \multicolumn{3}{c}{Tracking} & \multicolumn{3}{c}{Regression} \\
\cmidrule(lr){2-4} \cmidrule(lr){5-7}

Alternative hypothesis & User-Stage & User & Stage & User-Stage & User & Stage \\
\midrule
$\Delta$Pos, TFiLM \\
\hspace{4pt} $>$ PI-EMG-shuffled-U & 0.006 & 0.14 & 0.94 & 0.001 & 0.035 & 9.2e-24 \\
$\Delta$Pos, TFiLM \\
\hspace{4pt} $>$ PI-EMG-random-U & 0.0060 & 0.0016 & 1.1e-22 & 6.7e-5 & 0.0053 & 7.1e-28 \\
PI-EMG-random-U \\
\hspace{4pt} $>$ PI-EMG-U & 1.9e-6 & 5.2e-5 & 2.3e-8 & 0.00024 & 8.4e-5 & 0.9998 \\
$\Delta$Pos, TFiLM \\
\hspace{4pt} $>$ PI-EMG-U & 9.5e-7 & 9.5e-7 & 3.9e-26 & 1.9e-6 & 2.9e-6 & 1.6e-18 \\

\bottomrule
\end{tabular*}
\end{table*}

\subsection{\textit{emg2qwerty} training}
We trained \textit{emg2qwerty} decoding models by modifying \citeauthor{ortone2026efficient}'s \href{https://github.com/Neuro-Robotic-Touch-Laboratory/hybrid-networks-emg2qwerty}{codebase}.
We additionally added a global gradient norm clip threshold of 1.0 to encourage stable training.

\subsection{Prediction error across time and frequency}
\label{app:temporal}
These analyses use the Pos/Vel ST and MT models, without McLayers or TFiLM. They quantify the errors underlying the benchmark scores rather than introduce a separate model-selection criterion.

\begin{figure}[htbp]
\centering
\includegraphics[width=\textwidth]{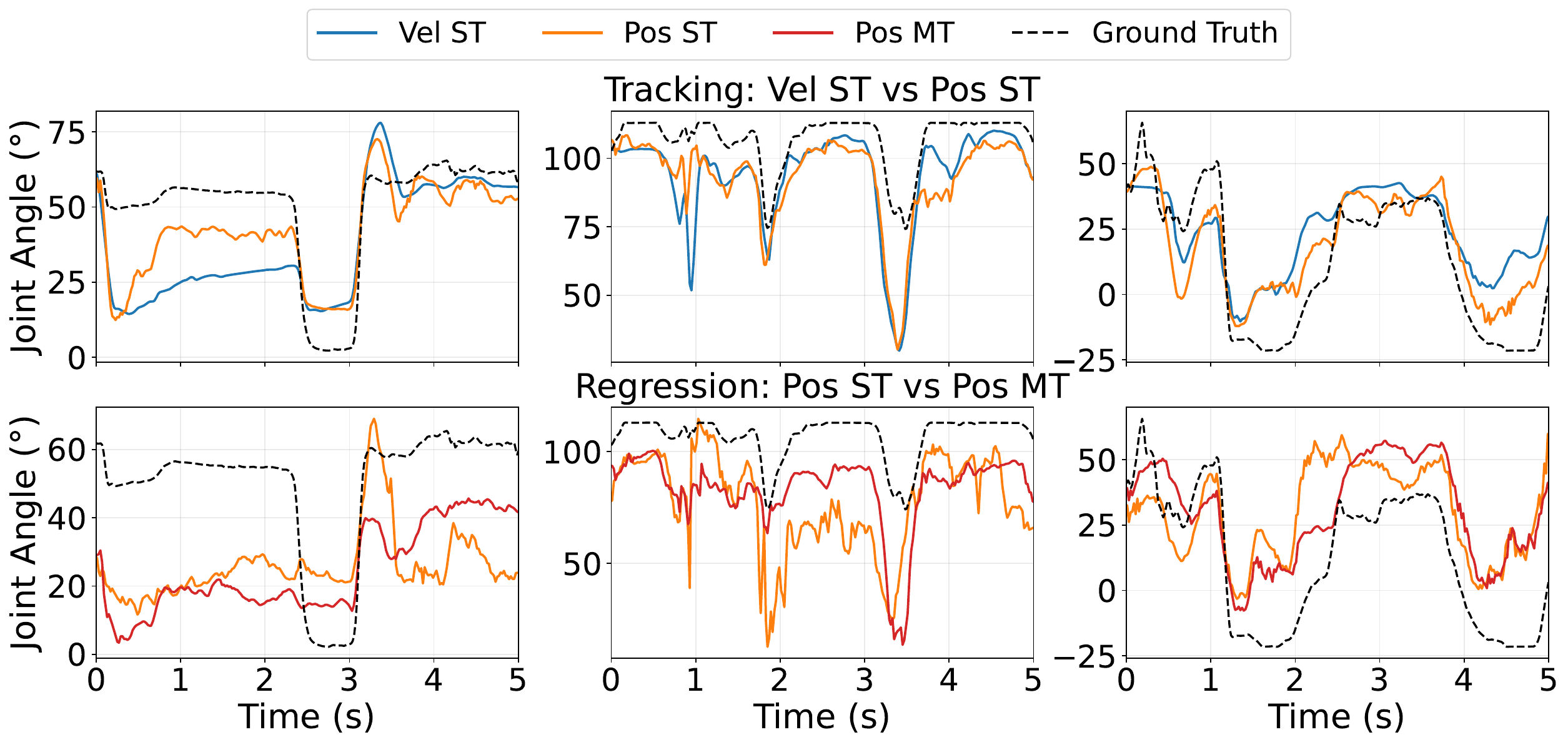}
\caption{Predictions on the same three example recordings. Top: Vel ST and Pos ST on Tracking. Bottom: Pos ST and Pos MT on Regression. Dashed black curves are ground truth. Only the models named for each row are plotted in that row.}
\label{fig:traces}
\end{figure}

\textbf{Trajectories and within-window error}
The two rows of Figure~\ref{fig:traces} use the same underlying recordings. The top row compares Pos ST and Vel ST on Tracking; the bottom compares Pos ST and Pos MT on Regression. Ground truth is the same, but the predictions differ because the tasks supply different initial-state information. Tracking Pos predictions show more rapid local fluctuations than Vel. Regression Pos MT has lower error and fewer local fluctuations than Pos ST in these examples.

Within-window AE is computed at each relative time in the existing 5\,s evaluation windows, then aggregated across examples. It is not computed from new sliding windows. Tracking error generally rises with time from initialization, whereas Regression error decreases as more sEMG context becomes available. MT reduces Regression error more rapidly (Figure~\ref{fig:mae_timecourse}).

\begin{figure}[htbp]
\centering
\includegraphics[width=\textwidth]{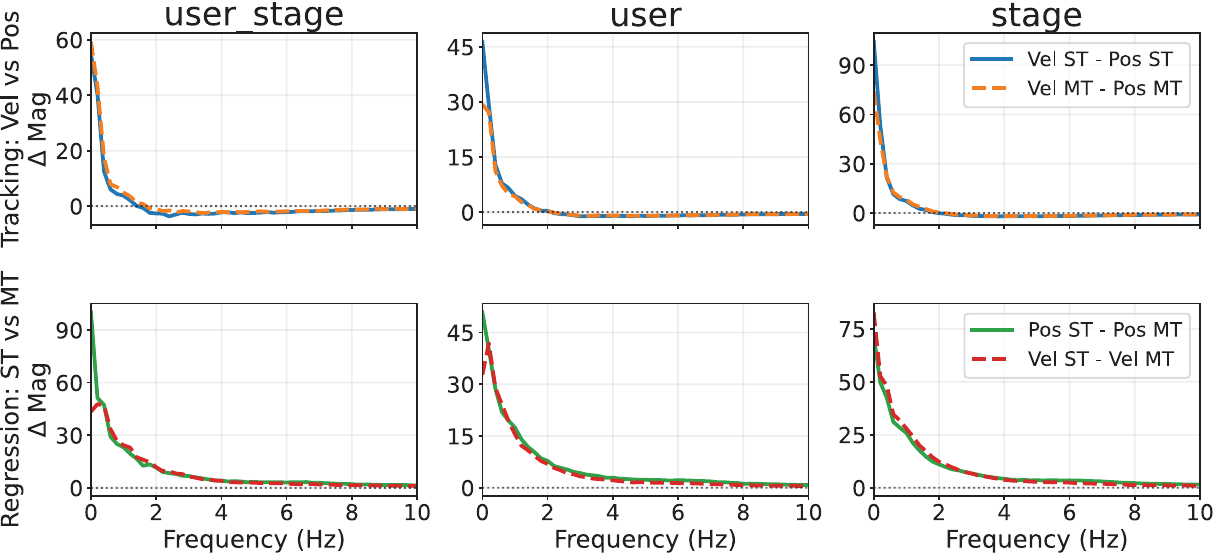}
\caption{Differences between mean residual-magnitude spectra, as defined in Equation~\ref{eq:residual_spectrum}. A positive difference favors the second-named model. The upper spectral row compares Vel with Pos on Tracking; the lower row compares ST with MT on Regression.}
\label{fig:frequency}
\end{figure}

\textbf{Residual spectra}
For each window and joint, define the residual $e_{n,j}=y_{n,j}-\hat y_{n,j}$. We take the magnitude of a one-sided real Fourier transform along the 5\,s time dimension and average these magnitudes over windows and joints. If $C_A(f)$ is the resulting mean residual magnitude for model $A$, a pairwise comparison plots
\begin{equation}
D_{A,B}(f)=C_A(f)-C_B(f).
\label{eq:residual_spectrum}
\end{equation}
Positive values indicate larger residual magnitude for the first-named model. Figure~\ref{fig:frequency} shows the 0--10\,Hz range. This compares residual amplitudes, rather than power or prediction smoothness.

Position decoding reduces low-frequency Tracking residual magnitudes while increasing higher-frequency residuals relative to velocity decoding. MT reduces Regression residual magnitudes over a broader frequency range. These observations help explain how a model can have lower overall error while retaining more high-frequency fluctuation.

\subsection{Adaptive filtering and the mean-speed--accuracy comparison}
\label{app:filter}
\textbf{Filter and evaluation procedure}
For each joint, the filter combines the current unfiltered prediction $x_t$ with its preceding filtered value $\tilde x_{t-1}$:
\begin{align}
\tilde x_t&=\alpha_t x_t+(1-\alpha_t)\tilde x_{t-1},\\
v_t&=\frac{|x_t-\tilde x_{t-1}|}{T_e},\qquad
\alpha_t=\frac{2\pi\beta v_tT_e}{1+2\pi\beta v_tT_e}.
\label{eq:filter}
\end{align}
Here $T_e$ is the sampling period and $v_t$ is a speed-like discrepancy. The recurrence is a first-order low-pass filter whose coefficient changes over time. Setting cutoff $f_c=\beta v_t$ in $\alpha=T_e/(T_e+(2\pi f_c)^{-1})$ gives Equation~\ref{eq:filter}. The update uses no future prediction. It is a simplified One Euro filter \citep{casiez20121}.

We sweep $\beta\in\{0.1,0.2,0.3,0.5,1,1.5,2,3,4,5,7.5,10\}$ for each model. Mean predicted speed is the mean absolute angular velocity over joints and time. Lower values reflect less predicted movement, which may result from reduced jitter or suppression of actual motion. We therefore report it together with AE and LD. The same $\beta$ can produce different speeds for different models. Plotting error against achieved mean speed permits comparison at matched values of this proxy. It does not measure response delay or closed-loop usability.

\begin{figure}[htbp]
\centering
\includegraphics[width=\textwidth]{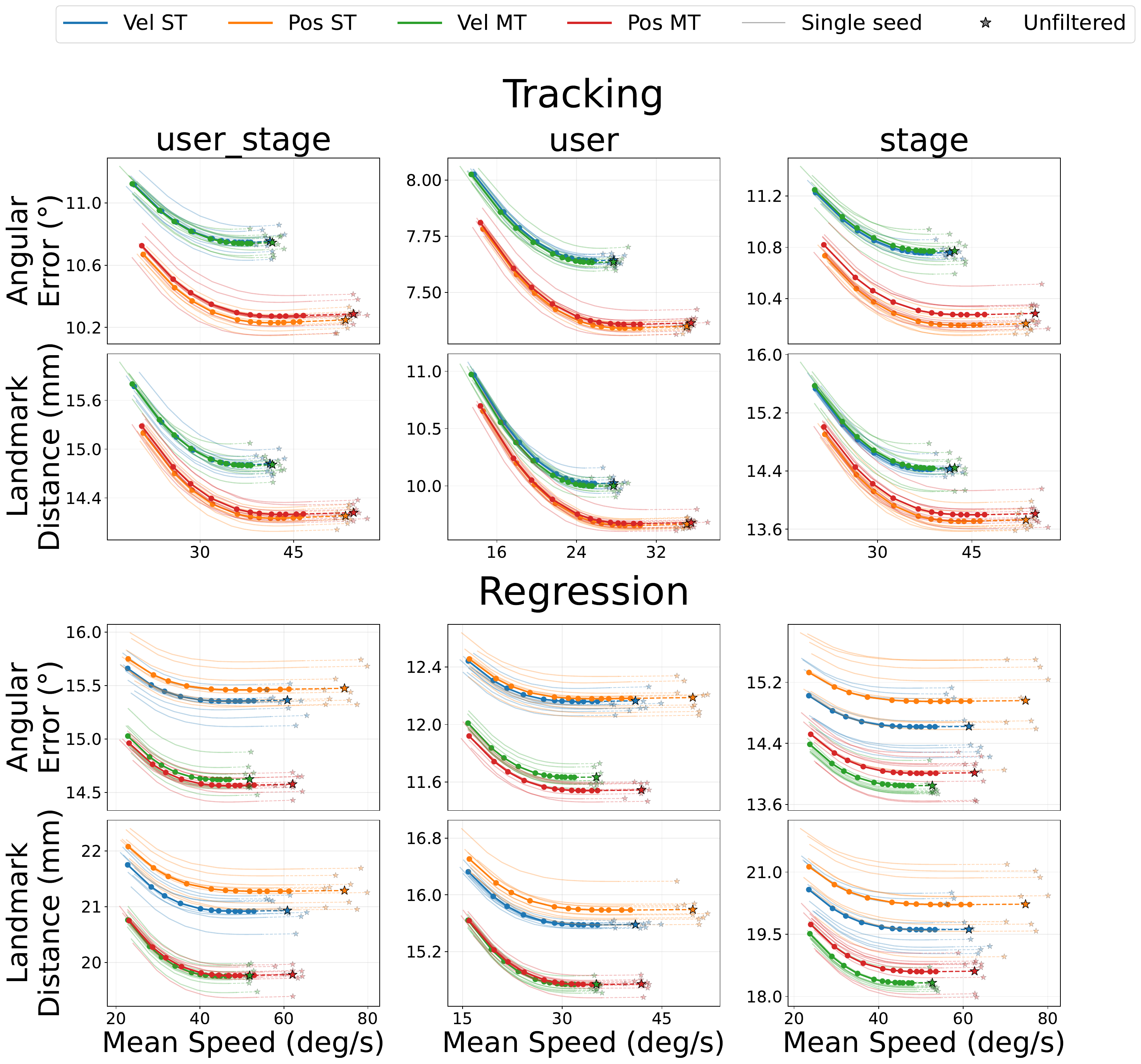}
\caption{AE and LD against mean predicted speed across the adaptive-filter sweep. Stars mark unfiltered predictions; thin lines show individual seeds. Top two rows: Tracking. Bottom two rows: Regression. Each point uses one value of $\beta$, but models are compared at achieved speed rather than at an identical filter parameter.}
\label{fig:filter_tradeoff}
\end{figure}

\textbf{Tracking and Regression results}
Unfiltered Pos trajectories have higher mean speed than Vel trajectories on Tracking. Filtering reduces mean speed, and Pos retains lower AE and LD over the overlapping speed range (Figure~\ref{fig:filter_tradeoff}, top). The raw smoothness difference therefore does not require choosing the less accurate decoder in this comparison.

On Regression, MT improves accuracy and lowers mean predicted speed for both output representations. Filtering ST predictions reduces their speed but does not recover the MT accuracy gain. At matched speed, MT Pos and Vel are close and both outperform ST models (Figure~\ref{fig:filter_tradeoff}, bottom). These results are specific to the Pos/Vel models tested; they are not measurements of filtered $\Delta$Pos or PI-EMG performance.

\begin{figure}[htbp]
\centering
\includegraphics[width=\textwidth]{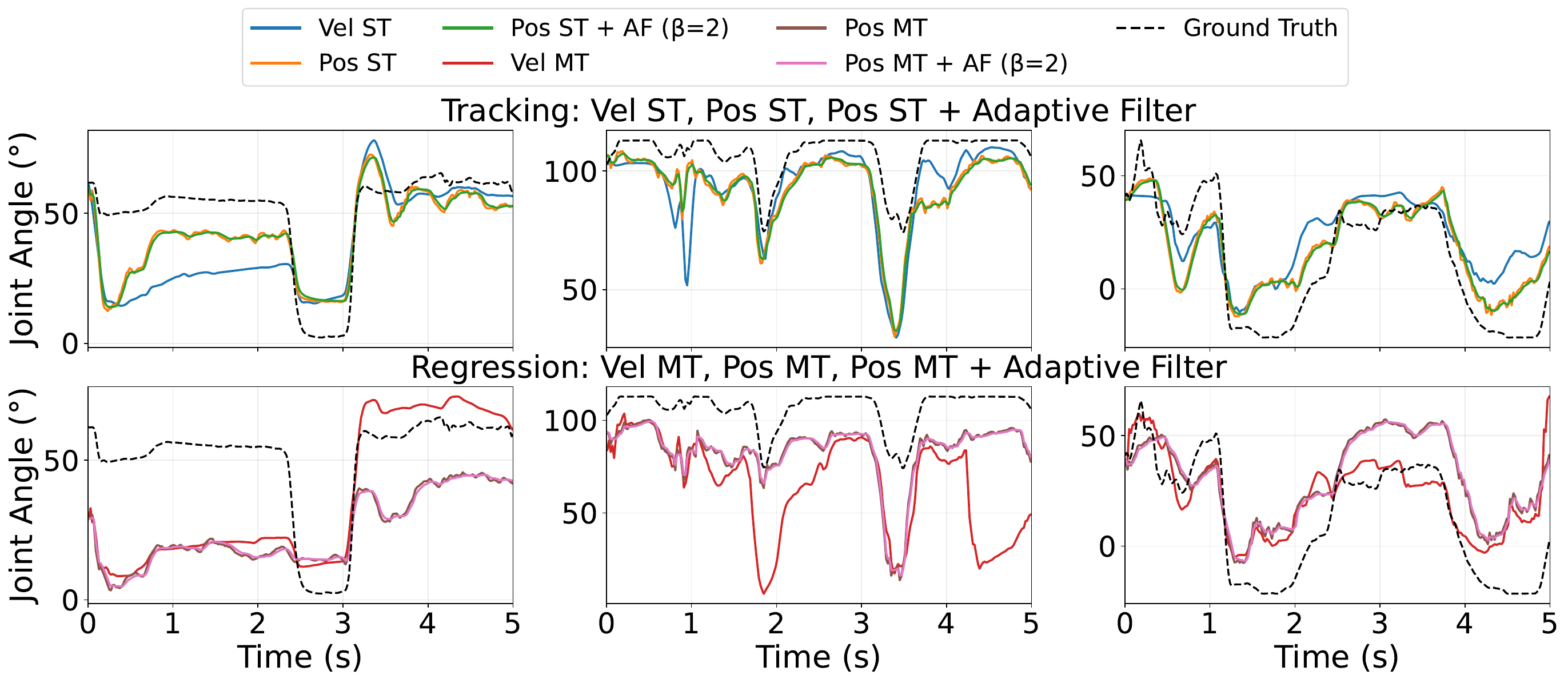}
\caption{Example trajectories before and after filtering with $\beta=2$. Top: Tracking Vel ST, Pos ST, and filtered Pos ST. Bottom: Regression Vel MT, Pos MT, and filtered Pos MT. Dashed black curves are ground truth.}
\label{fig:filter_examples}
\end{figure}

\subsection{Additional results}
We present several additional tables containing extended versions of tables and other related results.

\begin{table*}[h!]
\centering
\caption{Extended version of Table \ref{tab:tracking_regression_feedback_ablation_results}. Tracking and regression task mean absolute joint angular error (AE, $^\circ$) and landmark distance (LD, mm), mean $\pm$ sd across users, for single-task (ST), multi-task (MT), and feedback-ablated models ($-$FB).
Feedback-ablation rows are multi-task models trained without auto-regressive feedback.
$\Delta$Pos models were evaluated when the feedback was the output position (+FB) or the delta position (+FB-$\Delta$), or with feedback ablation ($-$FB), and do not have persistent reference pose inputs.
Static models use the initial pose (tracking) or per-joint median pose in the training set (regression).
}
\label{tab:tracking_regression_feedback_ablation_results_full}
\begin{tabular}{lcccccc}
\toprule
& \multicolumn{2}{c}{User-Stage} & \multicolumn{2}{c}{User} & \multicolumn{2}{c}{Stage} \\
\cmidrule(lr){2-3} \cmidrule(lr){4-5} \cmidrule(lr){6-7}
Model & AE ($^\circ$) & LD (mm) & AE ($^\circ$) & LD (mm) & AE ($^\circ$) & LD (mm) \\
\midrule

\multicolumn{7}{c}{\textbf{\textit{Tracking}}} \\
\addlinespace[0.2em]
Static & $14.29{\scriptscriptstyle\,\pm\,1.86}$ & $21.48{\scriptscriptstyle\,\pm\,2.33}$ & $10.48{\scriptscriptstyle\,\pm\,1.81}$ & $15.71{\scriptscriptstyle\,\pm\,2.98}$ & $14.86{\scriptscriptstyle\,\pm\,1.91}$ & $21.81{\scriptscriptstyle\,\pm\,2.58}$ \\
\arrayrulecolor{lightgray}
\cmidrule(lr){1-7}
\multicolumn{7}{l}{\textbf{Salter et al.}} \\
\addlinespace[0.2em]
emg2pose & $15.05{\scriptscriptstyle\,\pm\,1.22}$ & $20.69{\scriptscriptstyle\,\pm\,1.39}$ & $11.33{\scriptscriptstyle\,\pm\,1.10}$ & $14.75{\scriptscriptstyle\,\pm\,1.53}$ & $15.39{\scriptscriptstyle\,\pm\,1.50}$ & $20.88{\scriptscriptstyle\,\pm\,1.92}$ \\
vemg2pose & $11.03{\scriptscriptstyle\,\pm\,1.01}$ & $15.35{\scriptscriptstyle\,\pm\,1.46}$ & $7.70{\scriptscriptstyle\,\pm\,0.98}$ & $10.22{\scriptscriptstyle\,\pm\,1.54}$ & $11.20{\scriptscriptstyle\,\pm\,1.43}$ & $15.18{\scriptscriptstyle\,\pm\,1.81}$ \\
\arrayrulecolor{lightgray}
\cmidrule(lr){1-7}
\arrayrulecolor{black}
\multicolumn{7}{l}{\textbf{Ours}} \\
\addlinespace[0.2em]
Vel ST & $10.75{\scriptscriptstyle\,\pm\,0.93}$ & $14.82{\scriptscriptstyle\,\pm\,1.40}$ & $7.64{\scriptscriptstyle\,\pm\,0.94}$ & $10.02{\scriptscriptstyle\,\pm\,1.52}$ & $10.76{\scriptscriptstyle\,\pm\,1.34}$ & $14.43{\scriptscriptstyle\,\pm\,1.71}$ \\
\hspace{8pt} +MT & $10.75{\scriptscriptstyle\,\pm\,0.97}$ & $14.81{\scriptscriptstyle\,\pm\,1.41}$ & $7.64{\scriptscriptstyle\,\pm\,0.95}$ & $10.00{\scriptscriptstyle\,\pm\,1.53}$ & $10.77{\scriptscriptstyle\,\pm\,1.36}$ & $14.44{\scriptscriptstyle\,\pm\,1.75}$ \\
\hspace{16pt} $-$FB & $10.89{\scriptscriptstyle\,\pm\,0.97}$ & $14.97{\scriptscriptstyle\,\pm\,1.38}$ & $7.71{\scriptscriptstyle\,\pm\,0.93}$ & $10.09{\scriptscriptstyle\,\pm\,1.51}$ & $10.85{\scriptscriptstyle\,\pm\,1.34}$ & $14.49{\scriptscriptstyle\,\pm\,1.71}$ \\
Pos ST & $10.25{\scriptscriptstyle\,\pm\,0.93}$ & $14.18{\scriptscriptstyle\,\pm\,1.35}$ & $7.35{\scriptscriptstyle\,\pm\,0.92}$ & $9.67{\scriptscriptstyle\,\pm\,1.48}$ & $10.21{\scriptscriptstyle\,\pm\,1.32}$ & $13.73{\scriptscriptstyle\,\pm\,1.69}$ \\
\hspace{8pt} +MT & $10.29{\scriptscriptstyle\,\pm\,0.97}$ & $14.22{\scriptscriptstyle\,\pm\,1.37}$ & $7.36{\scriptscriptstyle\,\pm\,0.90}$ & $9.68{\scriptscriptstyle\,\pm\,1.46}$ & $10.28{\scriptscriptstyle\,\pm\,1.33}$ & $13.81{\scriptscriptstyle\,\pm\,1.70}$ \\
\hspace{16pt} $-$FB & $10.26{\scriptscriptstyle\,\pm\,0.98}$ & $14.21{\scriptscriptstyle\,\pm\,1.38}$ & $7.34{\scriptscriptstyle\,\pm\,0.90}$ & $9.66{\scriptscriptstyle\,\pm\,1.45}$ & $10.28{\scriptscriptstyle\,\pm\,1.35}$ & $13.82{\scriptscriptstyle\,\pm\,1.73}$ \\
\makebox[56pt][l]{$\Delta$Pos MT, $-$FB} & ${10.12}{\scriptscriptstyle\,\pm\,0.98}$ & ${14.02}{\scriptscriptstyle\,\pm\,1.39}$ & $\textbf{7.27}{\scriptscriptstyle\,\pm\,0.91}$ & $\textbf{9.55}{\scriptscriptstyle\,\pm\,1.47}$ & $\textbf{10.10}{\scriptscriptstyle\,\pm\,1.36}$ & $\textbf{13.56}{\scriptscriptstyle\,\pm\,1.75}$ \\
\hspace{8pt} +FB & $10.20{\scriptscriptstyle\,\pm\,1.02}$ & $14.15{\scriptscriptstyle\,\pm\,1.41}$ & $\textbf{7.27}{\scriptscriptstyle\,\pm\,0.92}$ & $9.60{\scriptscriptstyle\,\pm\,1.51}$ & $10.25{\scriptscriptstyle\,\pm\,1.38}$ & $13.81{\scriptscriptstyle\,\pm\,1.77}$ \\
\hspace{8pt} +FB-$\Delta$ & $\textbf{10.11}{\scriptscriptstyle\,\pm\,1.00}$ & $\textbf{13.99}{\scriptscriptstyle\,\pm\,1.34}$ & $7.28{\scriptscriptstyle\,\pm\,0.91}$ & $9.60{\scriptscriptstyle\,\pm\,1.47}$ & $10.18{\scriptscriptstyle\,\pm\,1.36}$ & $13.67{\scriptscriptstyle\,\pm\,1.73}$ \\

\arrayrulecolor{black}

\midrule

\multicolumn{7}{c}{\textbf{\textit{Regression}}} \\
\addlinespace[0.2em]
Static & $18.87{\scriptscriptstyle\,\pm\,2.01}$ & $28.77{\scriptscriptstyle\,\pm\,2.78}$ & $16.86{\scriptscriptstyle\,\pm\,1.80}$ & $25.17{\scriptscriptstyle\,\pm\,2.84}$ & $19.18{\scriptscriptstyle\,\pm\,1.71}$ & $28.57{\scriptscriptstyle\,\pm\,2.46}$ \\
\arrayrulecolor{lightgray}
\cmidrule(lr){1-7}
\multicolumn{7}{l}{\textbf{Salter et al.}} \\
\addlinespace[0.2em]
emg2pose & $15.57{\scriptscriptstyle\,\pm\,1.30}$ & $21.49{\scriptscriptstyle\,\pm\,1.71}$ & $12.57{\scriptscriptstyle\,\pm\,1.30}$ & $16.28{\scriptscriptstyle\,\pm\,1.81}$ & $15.17{\scriptscriptstyle\,\pm\,1.59}$ & $20.53{\scriptscriptstyle\,\pm\,2.13}$ \\
vemg2pose & $15.63{\scriptscriptstyle\,\pm\,1.37}$ & $21.30{\scriptscriptstyle\,\pm\,1.87}$ & $12.24{\scriptscriptstyle\,\pm\,1.34}$ & $15.82{\scriptscriptstyle\,\pm\,1.90}$ & $15.22{\scriptscriptstyle\,\pm\,1.58}$ & $20.38{\scriptscriptstyle\,\pm\,2.07}$ \\
\arrayrulecolor{lightgray}
\cmidrule(lr){1-7}
\arrayrulecolor{black}
\multicolumn{7}{l}{\textbf{Ours}} \\
Vel ST & $15.35{\scriptscriptstyle\,\pm\,1.32}$ & $20.92{\scriptscriptstyle\,\pm\,1.87}$ & $12.17{\scriptscriptstyle\,\pm\,1.31}$ & $15.58{\scriptscriptstyle\,\pm\,1.85}$ & $14.62{\scriptscriptstyle\,\pm\,1.65}$ & $19.62{\scriptscriptstyle\,\pm\,2.21}$ \\
\hspace{8pt} +MT & $14.63{\scriptscriptstyle\,\pm\,1.34}$ & $19.77{\scriptscriptstyle\,\pm\,1.95}$ & $11.64{\scriptscriptstyle\,\pm\,1.25}$ & $14.74{\scriptscriptstyle\,\pm\,1.74}$ & $13.85{\scriptscriptstyle\,\pm\,1.62}$ & $18.33{\scriptscriptstyle\,\pm\,2.16}$ \\
\hspace{14pt} $-$FB & $14.98{\scriptscriptstyle\,\pm\,1.30}$ & $20.16{\scriptscriptstyle\,\pm\,1.95}$ & $11.91{\scriptscriptstyle\,\pm\,1.19}$ & $15.07{\scriptscriptstyle\,\pm\,1.64}$ & $14.28{\scriptscriptstyle\,\pm\,1.56}$ & $18.78{\scriptscriptstyle\,\pm\,2.05}$ \\
Pos ST & $15.47{\scriptscriptstyle\,\pm\,1.30}$ & $21.29{\scriptscriptstyle\,\pm\,1.82}$ & $12.19{\scriptscriptstyle\,\pm\,1.27}$ & $15.79{\scriptscriptstyle\,\pm\,1.80}$ & $14.96{\scriptscriptstyle\,\pm\,1.63}$ & $20.23{\scriptscriptstyle\,\pm\,2.15}$ \\
\hspace{8pt} +MT & $14.58{\scriptscriptstyle\,\pm\,1.29}$ & $19.78{\scriptscriptstyle\,\pm\,1.83}$ & $11.54{\scriptscriptstyle\,\pm\,1.19}$ & $14.74{\scriptscriptstyle\,\pm\,1.64}$ & $14.02{\scriptscriptstyle\,\pm\,1.62}$ & $18.61{\scriptscriptstyle\,\pm\,2.16}$ \\
\hspace{14pt} $-$FB & $\textbf{14.47}{\scriptscriptstyle\,\pm\,1.25}$ & $19.69{\scriptscriptstyle\,\pm\,1.87}$ & $\textbf{11.51}{\scriptscriptstyle\,\pm\,1.19}$ & $\textbf{14.66}{\scriptscriptstyle\,\pm\,1.63}$ & $14.02{\scriptscriptstyle\,\pm\,1.61}$ & $18.64{\scriptscriptstyle\,\pm\,2.16}$ \\
\makebox[56pt][l]{$\Delta$Pos MT, $-$FB} & $14.49{\scriptscriptstyle\,\pm\,1.29}$ & $\textbf{19.60}{\scriptscriptstyle\,\pm\,1.94}$ & $11.57{\scriptscriptstyle\,\pm\,1.20}$ & $14.68{\scriptscriptstyle\,\pm\,1.60}$ & $\textbf{13.89}{\scriptscriptstyle\,\pm\,1.63}$ & $\textbf{18.31}{\scriptscriptstyle\,\pm\,2.16}$ \\
\hspace{8pt} +FB & $14.55{\scriptscriptstyle\,\pm\,1.29}$ & $19.74{\scriptscriptstyle\,\pm\,1.90}$ & $11.61{\scriptscriptstyle\,\pm\,1.22}$ & $14.75{\scriptscriptstyle\,\pm\,1.65}$ & $13.91{\scriptscriptstyle\,\pm\,1.67}$ & $18.43{\scriptscriptstyle\,\pm\,2.22}$ \\
\hspace{8pt} +FB-$\Delta$ & $14.64{\scriptscriptstyle\,\pm\,1.39}$ & $19.89{\scriptscriptstyle\,\pm\,2.00}$ & $11.60{\scriptscriptstyle\,\pm\,1.24}$ & $14.84{\scriptscriptstyle\,\pm\,1.67}$ & $14.14{\scriptscriptstyle\,\pm\,1.64}$ & $18.76{\scriptscriptstyle\,\pm\,2.17}$ \\

\arrayrulecolor{black}
\bottomrule
\end{tabular}
\end{table*}

\begin{table*}[ht]
\centering
\caption{Results for multi-task (MT) models that predict the delta-position from initial pose ($\Delta$Pos) for varying forms of LSTM feedback (FB).
FB inputs the predicted position, i.e. initial position + $\Delta$, as feedback.
FB-$\Delta$ inputs the most recently predicted $\Delta$ value itself.
The $-$FB model, i.e. feedback ablation, inputs the learned position embedding on non-initial time-steps. 
These models do not use persistent reference pose inputs.
}
\label{tab:delta_feedback}
\begin{tabular*}{\textwidth}{@{\extracolsep{\fill}}l c c c c c c}
\toprule
& \multicolumn{2}{c}{User-Stage} & \multicolumn{2}{c}{User} & \multicolumn{2}{c}{Stage} \\
\cmidrule(lr){2-3} \cmidrule(lr){4-5} \cmidrule(lr){6-7}
Model & AE ($^\circ$) & LD (mm) & AE ($^\circ$) & LD (mm) & AE ($^\circ$) & LD (mm) \\
\midrule

\multicolumn{7}{c}{\textbf{\textit{Tracking}}} \\
$\Delta$Pos MT, FB & $10.20{\scriptscriptstyle\,\pm\,1.02}$ & $14.15{\scriptscriptstyle\,\pm\,1.41}$ & $\textbf{7.27}{\scriptscriptstyle\,\pm\,0.92}$ & $9.60{\scriptscriptstyle\,\pm\,1.51}$ & $10.25{\scriptscriptstyle\,\pm\,1.38}$ & $13.81{\scriptscriptstyle\,\pm\,1.77}$ \\
\makebox[54pt][l]{$\Delta$Pos MT, FB-$\Delta$} & $\textbf{10.11}{\scriptscriptstyle\,\pm\,1.00}$ & $\textbf{13.99}{\scriptscriptstyle\,\pm\,1.34}$ & $7.28{\scriptscriptstyle\,\pm\,0.91}$ & $9.60{\scriptscriptstyle\,\pm\,1.47}$ & $10.18{\scriptscriptstyle\,\pm\,1.36}$ & $13.67{\scriptscriptstyle\,\pm\,1.73}$ \\
$\Delta$Pos MT, $-$FB & $10.12{\scriptscriptstyle\,\pm\,0.98}$ & $14.02{\scriptscriptstyle\,\pm\,1.39}$ & $\textbf{7.27}{\scriptscriptstyle\,\pm\,0.91}$ & $\textbf{9.55}{\scriptscriptstyle\,\pm\,1.47}$ & $\textbf{10.10}{\scriptscriptstyle\,\pm\,1.36}$ & $\textbf{13.56}{\scriptscriptstyle\,\pm\,1.75}$ \\

\midrule 

\multicolumn{7}{c}{\textbf{\textit{Regression}}} \\
$\Delta$Pos MT, FB & $14.55{\scriptscriptstyle\,\pm\,1.29}$ & $19.74{\scriptscriptstyle\,\pm\,1.90}$ & $11.61{\scriptscriptstyle\,\pm\,1.22}$ & $14.75{\scriptscriptstyle\,\pm\,1.65}$ & $13.91{\scriptscriptstyle\,\pm\,1.67}$ & $18.43{\scriptscriptstyle\,\pm\,2.22}$ \\
\makebox[54pt][l]{$\Delta$Pos MT, FB-$\Delta$} & $14.64{\scriptscriptstyle\,\pm\,1.39}$ & $19.89{\scriptscriptstyle\,\pm\,2.00}$ & $11.60{\scriptscriptstyle\,\pm\,1.24}$ & $14.84{\scriptscriptstyle\,\pm\,1.67}$ & $14.14{\scriptscriptstyle\,\pm\,1.64}$ & $18.76{\scriptscriptstyle\,\pm\,2.17}$ \\
$\Delta$Pos MT, $-$FB & $\textbf{14.49}{\scriptscriptstyle\,\pm\,1.29}$ & $\textbf{19.60}{\scriptscriptstyle\,\pm\,1.94}$ & $\textbf{11.57}{\scriptscriptstyle\,\pm\,1.20}$ & $\textbf{14.68}{\scriptscriptstyle\,\pm\,1.60}$ & $\textbf{13.89}{\scriptscriptstyle\,\pm\,1.63}$ & $\textbf{18.31}{\scriptscriptstyle\,\pm\,2.16}$ \\

\bottomrule
\end{tabular*}
\end{table*}

\begin{table*}[t!]
\caption{
Tracking and regression MAE angular error (AE, $^\circ$) and mean landmark distance (LD, mm) for $\Delta$Pos models without persistent reference pose inputs.
User-side McLayers were placed after the inputs, applied to electrode signals (+eU), after the CNN features (+fU), or at both locations (+U).
Sample McLayers were placed after the CNN or after the +fU layer (+S).
The \citet{salter2024emg2pose} results display their best performance (\ref{app:evaluation}).
}
\label{tab:delta_mclayers_all}
\begin{tabular*}{\textwidth}{@{\extracolsep{\fill}}l c c c c c c}
\toprule
& \multicolumn{2}{c}{User-Stage} & \multicolumn{2}{c}{User} & \multicolumn{2}{c}{Stage} \\
\cmidrule(lr){2-3} \cmidrule(lr){4-5} \cmidrule(lr){6-7}
Model & AE ($^\circ$) & LD (mm) & AE ($^\circ$) & LD (mm) & AE ($^\circ$) & LD (mm) \\
\midrule

\multicolumn{7}{c}{\textbf{\textit{Tracking}}} \\
\citeauthor{salter2024emg2pose} & $11.03{\scriptscriptstyle\,\pm\,1.01}$ & $15.35{\scriptscriptstyle\,\pm\,1.46}$ & $7.70{\scriptscriptstyle\,\pm\,0.98}$ & $10.22{\scriptscriptstyle\,\pm\,1.54}$ & $11.20{\scriptscriptstyle\,\pm\,1.43}$ & $15.18{\scriptscriptstyle\,\pm\,1.81}$ \\
\arrayrulecolor{lightgray}
\cmidrule(lr){1-7}
\arrayrulecolor{black}
$\Delta$Pos & $10.12{\scriptscriptstyle\,\pm\,0.98}$ & $14.02{\scriptscriptstyle\,\pm\,1.39}$ & $7.27{\scriptscriptstyle\,\pm\,0.91}$ & $9.55{\scriptscriptstyle\,\pm\,1.47}$ & $10.10{\scriptscriptstyle\,\pm\,1.36}$ & $13.56{\scriptscriptstyle\,\pm\,1.75}$ \\

\hspace{6pt} +eU & $9.98{\scriptscriptstyle\,\pm\,0.98}$ & $13.77{\scriptscriptstyle\,\pm\,1.33}$ & $7.21{\scriptscriptstyle\,\pm\,0.90}$ & $9.47{\scriptscriptstyle\,\pm\,1.46}$ & $10.08{\scriptscriptstyle\,\pm\,1.35}$ & $13.54{\scriptscriptstyle\,\pm\,1.72}$ \\

\hspace{6pt} +fU & $9.84{\scriptscriptstyle\,\pm\,0.97}$ & $13.58{\scriptscriptstyle\,\pm\,1.32}$ & $7.11{\scriptscriptstyle\,\pm\,0.88}$ & $9.32{\scriptscriptstyle\,\pm\,1.40}$ & $9.98{\scriptscriptstyle\,\pm\,1.34}$ & $13.37{\scriptscriptstyle\,\pm\,1.72}$ \\

\hspace{6pt} +U & $9.75{\scriptscriptstyle\,\pm\,0.97}$ & $13.41{\scriptscriptstyle\,\pm\,1.28}$ & $7.08{\scriptscriptstyle\,\pm\,0.86}$ & $9.25{\scriptscriptstyle\,\pm\,1.38}$ & $9.95{\scriptscriptstyle\,\pm\,1.33}$ & $13.34{\scriptscriptstyle\,\pm\,1.70}$ \\

\hspace{6pt} +S & $9.83{\scriptscriptstyle\,\pm\,0.94}$ & $13.54{\scriptscriptstyle\,\pm\,1.28}$ & $7.11{\scriptscriptstyle\,\pm\,0.89}$ & $9.29{\scriptscriptstyle\,\pm\,1.44}$ & $9.81{\scriptscriptstyle\,\pm\,1.31}$ & $13.11{\scriptscriptstyle\,\pm\,1.66}$ \\

\hspace{6pt} +U +S & $9.72{\scriptscriptstyle\,\pm\,0.92}$ & $13.44{\scriptscriptstyle\,\pm\,1.24}$ & $7.08{\scriptscriptstyle\,\pm\,0.85}$ & $9.28{\scriptscriptstyle\,\pm\,1.40}$ & $9.96{\scriptscriptstyle\,\pm\,1.34}$ & $13.41{\scriptscriptstyle\,\pm\,1.70}$ \\

\midrule 

\multicolumn{7}{c}{\textbf{\textit{Regression}}} \\
\citeauthor{salter2024emg2pose} & $15.57{\scriptscriptstyle\,\pm\,1.30}$ & $21.30{\scriptscriptstyle\,\pm\,1.87}$ & $12.24{\scriptscriptstyle\,\pm\,1.34}$ & $15.82{\scriptscriptstyle\,\pm\,1.90}$ & $15.17{\scriptscriptstyle\,\pm\,1.59}$ & $20.38{\scriptscriptstyle\,\pm\,2.07}$ \\
\arrayrulecolor{lightgray}
\cmidrule(lr){1-7}
\arrayrulecolor{black}
$\Delta$Pos & $14.49{\scriptscriptstyle\,\pm\,1.29}$ & $19.60{\scriptscriptstyle\,\pm\,1.94}$ & $11.57{\scriptscriptstyle\,\pm\,1.20}$ & $14.68{\scriptscriptstyle\,\pm\,1.60}$ & $13.89{\scriptscriptstyle\,\pm\,1.63}$ & $18.31{\scriptscriptstyle\,\pm\,2.16}$ \\

\hspace{6pt} +eU & $14.23{\scriptscriptstyle\,\pm\,1.28}$ & $19.15{\scriptscriptstyle\,\pm\,1.83}$ & $11.44{\scriptscriptstyle\,\pm\,1.22}$ & $14.43{\scriptscriptstyle\,\pm\,1.69}$ & $13.61{\scriptscriptstyle\,\pm\,1.65}$ & $17.93{\scriptscriptstyle\,\pm\,2.21}$ \\

\hspace{6pt} +fU & $14.14{\scriptscriptstyle\,\pm\,1.32}$ & $19.10{\scriptscriptstyle\,\pm\,1.93}$ & $11.31{\scriptscriptstyle\,\pm\,1.15}$ & $14.32{\scriptscriptstyle\,\pm\,1.54}$ & $13.85{\scriptscriptstyle\,\pm\,1.62}$ & $18.31{\scriptscriptstyle\,\pm\,2.14}$ \\

\hspace{6pt} +U & $13.93{\scriptscriptstyle\,\pm\,1.31}$ & $18.67{\scriptscriptstyle\,\pm\,1.77}$ & $11.26{\scriptscriptstyle\,\pm\,1.14}$ & $14.19{\scriptscriptstyle\,\pm\,1.50}$ & $13.84{\scriptscriptstyle\,\pm\,1.65}$ & $18.19{\scriptscriptstyle\,\pm\,2.22}$ \\

\hspace{6pt} +S & $14.16{\scriptscriptstyle\,\pm\,1.32}$ & $19.16{\scriptscriptstyle\,\pm\,1.87}$ & $11.35{\scriptscriptstyle\,\pm\,1.18}$ & $14.39{\scriptscriptstyle\,\pm\,1.55}$ & $13.79{\scriptscriptstyle\,\pm\,1.57}$ & $18.17{\scriptscriptstyle\,\pm\,2.08}$ \\

\hspace{6pt} +U +S & $14.13{\scriptscriptstyle\,\pm\,1.28}$ & $19.08{\scriptscriptstyle\,\pm\,1.81}$ & $11.31{\scriptscriptstyle\,\pm\,1.01}$ & $14.32{\scriptscriptstyle\,\pm\,1.39}$ & $14.20{\scriptscriptstyle\,\pm\,1.74}$ & $18.71{\scriptscriptstyle\,\pm\,2.24}$ \\

\bottomrule
\end{tabular*}
\end{table*}

\begin{table*}[t!]
\caption{
Comparison of MAE angular error (AE, $^\circ$) and mean landmark distance (LD, mm) for PI-EMG models when the reference pose is persistently input (standard PI-EMG) or omitted.
The persistent reference pose input improves longer horizon decoding ($>20$~s), which is not tested by the standard \textit{emg2pose} task (Figure \ref{fig:long_decoding}).
The PI-EMG-Session model uses McLayers conditioned on session ID, where session McLayers replace the user-side McLayers of PI-EMG-U.
}
\label{tab:reference_pose}
\begin{tabular*}{\textwidth}{@{\extracolsep{\fill}}l c c c c c c}
\toprule
& \multicolumn{2}{c}{User-Stage} & \multicolumn{2}{c}{User} & \multicolumn{2}{c}{Stage} \\
\cmidrule(lr){2-3} \cmidrule(lr){4-5} \cmidrule(lr){6-7}
Model & AE ($^\circ$) & LD (mm) & AE ($^\circ$) & LD (mm) & AE ($^\circ$) & LD (mm) \\
\midrule

\multicolumn{7}{c}{\textbf{\textit{Tracking}}} \\

\makebox[0pt][l]{\textbf{PI-EMG} (without persistent reference pose)} \\
\addlinespace[0.2em]
$\Delta$Pos & $10.12{\scriptscriptstyle\,\pm\,0.98}$ & $14.02{\scriptscriptstyle\,\pm\,1.39}$ & $7.27{\scriptscriptstyle\,\pm\,0.91}$ & $9.55{\scriptscriptstyle\,\pm\,1.47}$ & $10.10{\scriptscriptstyle\,\pm\,1.36}$ & $13.56{\scriptscriptstyle\,\pm\,1.75}$ \\
$\Delta$Pos, TFiLM & $9.92{\scriptscriptstyle\,\pm\,0.97}$ & $13.66{\scriptscriptstyle\,\pm\,1.34}$ & $7.21{\scriptscriptstyle\,\pm\,0.91}$ & $9.44{\scriptscriptstyle\,\pm\,1.51}$ & $9.89{\scriptscriptstyle\,\pm\,1.35}$ & $13.18{\scriptscriptstyle\,\pm\,1.74}$ \\
PI-EMG-U & $9.57{\scriptscriptstyle\,\pm\,0.90}$ & $13.10{\scriptscriptstyle\,\pm\,1.24}$ & $7.00{\scriptscriptstyle\,\pm\,0.85}$ & $9.10{\scriptscriptstyle\,\pm\,1.40}$ & $9.75{\scriptscriptstyle\,\pm\,1.31}$ & $13.00{\scriptscriptstyle\,\pm\,1.68}$ \\
PI-EMG-S & $9.63{\scriptscriptstyle\,\pm\,0.93}$ & $13.22{\scriptscriptstyle\,\pm\,1.30}$ & $7.02{\scriptscriptstyle\,\pm\,0.87}$ & $9.15{\scriptscriptstyle\,\pm\,1.43}$ & $\textbf{9.62}{\scriptscriptstyle\,\pm\,1.31}$ & $\textbf{12.82}{\scriptscriptstyle\,\pm\,1.68}$ \\
PI-EMG-US & $\textbf{9.45}{\scriptscriptstyle\,\pm\,0.90}$ & $\textbf{12.95}{\scriptscriptstyle\,\pm\,1.28}$ & $\textbf{6.95}{\scriptscriptstyle\,\pm\,0.83}$ & $\textbf{9.05}{\scriptscriptstyle\,\pm\,1.35}$ & $9.66{\scriptscriptstyle\,\pm\,1.30}$ & $12.86{\scriptscriptstyle\,\pm\,1.64}$ \\
\arrayrulecolor{lightgray}
\cmidrule(lr){1-7}
\arrayrulecolor{black}
\makebox[0pt][l]{\textbf{PI-EMG} (with persistent reference pose)} \\
\addlinespace[0.2em]
$\Delta$Pos & $10.17{\scriptscriptstyle\,\pm\,1.01}$ & $14.08{\scriptscriptstyle\,\pm\,1.38}$ & $7.30{\scriptscriptstyle\,\pm\,0.91}$ & $9.63{\scriptscriptstyle\,\pm\,1.49}$ & $10.13{\scriptscriptstyle\,\pm\,1.34}$ & $13.61{\scriptscriptstyle\,\pm\,1.71}$ \\
$\Delta$Pos, TFiLM & $9.97{\scriptscriptstyle\,\pm\,1.00}$ & $13.77{\scriptscriptstyle\,\pm\,1.38}$ & $7.20{\scriptscriptstyle\,\pm\,0.92}$ & $9.45{\scriptscriptstyle\,\pm\,1.49}$ & $9.95{\scriptscriptstyle\,\pm\,1.34}$ & $13.32{\scriptscriptstyle\,\pm\,1.70}$ \\
PI-EMG-Session & $9.57{\scriptscriptstyle\,\pm\,0.87}$ & $13.10{\scriptscriptstyle\,\pm\,1.24}$ & $7.01{\scriptscriptstyle\,\pm\,0.87}$ & $9.12{\scriptscriptstyle\,\pm\,1.42}$ & $9.69{\scriptscriptstyle\,\pm\,1.30}$ & $12.90{\scriptscriptstyle\,\pm\,1.64}$ \\

PI-EMG-U & $9.53{\scriptscriptstyle\,\pm\,0.90}$ & $13.07{\scriptscriptstyle\,\pm\,1.27}$ & $6.99{\scriptscriptstyle\,\pm\,0.86}$ & $9.10{\scriptscriptstyle\,\pm\,1.40}$ & $9.65{\scriptscriptstyle\,\pm\,1.30}$ & $12.86{\scriptscriptstyle\,\pm\,1.65}$ \\
PI-EMG-S & $9.68{\scriptscriptstyle\,\pm\,0.93}$ & $13.28{\scriptscriptstyle\,\pm\,1.32}$ & $7.02{\scriptscriptstyle\,\pm\,0.86}$ & $9.14{\scriptscriptstyle\,\pm\,1.41}$ & $9.61{\scriptscriptstyle\,\pm\,1.29}$ & $12.77{\scriptscriptstyle\,\pm\,1.65}$ \\
PI-EMG-US & $\textbf{9.42}{\scriptscriptstyle\,\pm\,0.90}$ & $\textbf{12.83}{\scriptscriptstyle\,\pm\,1.26}$ & $\textbf{6.93}{\scriptscriptstyle\,\pm\,0.84}$ & $\textbf{8.99}{\scriptscriptstyle\,\pm\,1.36}$ & $\textbf{9.59}{\scriptscriptstyle\,\pm\,1.30}$ & $\textbf{12.71}{\scriptscriptstyle\,\pm\,1.63}$ \\

\midrule 

\multicolumn{7}{c}{\textbf{\textit{Regression}}} \\

\makebox[0pt][l]{\textbf{PI-EMG} (without persistent reference pose)} \\
\addlinespace[0.2em]
$\Delta$Pos & $14.49{\scriptscriptstyle\,\pm\,1.29}$ & $19.60{\scriptscriptstyle\,\pm\,1.94}$ & $11.57{\scriptscriptstyle\,\pm\,1.20}$ & $14.68{\scriptscriptstyle\,\pm\,1.60}$ & $13.89{\scriptscriptstyle\,\pm\,1.63}$ & $18.31{\scriptscriptstyle\,\pm\,2.16}$ \\
$\Delta$Pos, TFiLM & $14.22{\scriptscriptstyle\,\pm\,1.35}$ & $19.11{\scriptscriptstyle\,\pm\,2.00}$ & $11.36{\scriptscriptstyle\,\pm\,1.20}$ & $14.40{\scriptscriptstyle\,\pm\,1.68}$ & $13.76{\scriptscriptstyle\,\pm\,1.67}$ & $18.00{\scriptscriptstyle\,\pm\,2.20}$ \\
PI-EMG-U & $\textbf{13.57}{\scriptscriptstyle\,\pm\,1.25}$ & $\textbf{18.02}{\scriptscriptstyle\,\pm\,1.79}$ & $11.11{\scriptscriptstyle\,\pm\,1.08}$ & $\textbf{13.87}{\scriptscriptstyle\,\pm\,1.50}$ & $13.42{\scriptscriptstyle\,\pm\,1.59}$ & $17.48{\scriptscriptstyle\,\pm\,2.10}$ \\
PI-EMG-S & $13.83{\scriptscriptstyle\,\pm\,1.29}$ & $18.56{\scriptscriptstyle\,\pm\,1.96}$ & $11.12{\scriptscriptstyle\,\pm\,1.14}$ & $14.02{\scriptscriptstyle\,\pm\,1.60}$ & $\textbf{13.38}{\scriptscriptstyle\,\pm\,1.58}$ & $\textbf{17.43}{\scriptscriptstyle\,\pm\,2.06}$ \\
PI-EMG-US & $13.67{\scriptscriptstyle\,\pm\,1.24}$ & $18.30{\scriptscriptstyle\,\pm\,1.86}$ & $\textbf{11.07}{\scriptscriptstyle\,\pm\,1.02}$ & $13.90{\scriptscriptstyle\,\pm\,1.40}$ & $13.67{\scriptscriptstyle\,\pm\,1.64}$ & $17.85{\scriptscriptstyle\,\pm\,2.10}$ \\

\arrayrulecolor{lightgray}
\cmidrule(lr){1-7}
\arrayrulecolor{black}
\makebox[0pt][l]{\textbf{PI-EMG} (with persistent reference pose)} \\
\addlinespace[0.2em]
$\Delta$Pos & $14.56{\scriptscriptstyle\,\pm\,1.39}$ & $19.71{\scriptscriptstyle\,\pm\,2.11}$ & $11.63{\scriptscriptstyle\,\pm\,1.28}$ & $14.77{\scriptscriptstyle\,\pm\,1.73}$ & $13.86{\scriptscriptstyle\,\pm\,1.67}$ & $18.30{\scriptscriptstyle\,\pm\,2.22}$ \\
$\Delta$Pos, TFiLM & $14.29{\scriptscriptstyle\,\pm\,1.39}$ & $19.24{\scriptscriptstyle\,\pm\,2.05}$ & $11.38{\scriptscriptstyle\,\pm\,1.18}$ & $14.37{\scriptscriptstyle\,\pm\,1.58}$ & $13.69{\scriptscriptstyle\,\pm\,1.63}$ & $18.00{\scriptscriptstyle\,\pm\,2.15}$ \\

PI-EMG-Session & $13.53{\scriptscriptstyle\,\pm\,1.26}$ & $18.00{\scriptscriptstyle\,\pm\,1.89}$ & $11.06{\scriptscriptstyle\,\pm\,1.08}$ & $13.83{\scriptscriptstyle\,\pm\,1.46}$ & $13.35{\scriptscriptstyle\,\pm\,1.57}$ & $17.37{\scriptscriptstyle\,\pm\,2.05}$ \\

PI-EMG-U & $\textbf{13.49}{\scriptscriptstyle\,\pm\,1.32}$ & $\textbf{17.95}{\scriptscriptstyle\,\pm\,1.88}$ & $11.03{\scriptscriptstyle\,\pm\,1.10}$ & $\textbf{13.76}{\scriptscriptstyle\,\pm\,1.48}$ & $13.28{\scriptscriptstyle\,\pm\,1.61}$ & $17.28{\scriptscriptstyle\,\pm\,2.10}$ \\

PI-EMG-S & $13.75{\scriptscriptstyle\,\pm\,1.36}$ & $18.41{\scriptscriptstyle\,\pm\,2.04}$ & $11.11{\scriptscriptstyle\,\pm\,1.15}$ & $13.93{\scriptscriptstyle\,\pm\,1.52}$ & $\textbf{13.16}{\scriptscriptstyle\,\pm\,1.57}$ & $\textbf{17.12}{\scriptscriptstyle\,\pm\,2.07}$ \\
PI-EMG-US & $13.54{\scriptscriptstyle\,\pm\,1.29}$ & $18.09{\scriptscriptstyle\,\pm\,1.93}$ & $\textbf{11.01}{\scriptscriptstyle\,\pm\,1.02}$ & $13.81{\scriptscriptstyle\,\pm\,1.37}$ & $13.51{\scriptscriptstyle\,\pm\,1.63}$ & $17.64{\scriptscriptstyle\,\pm\,2.10}$ \\

\bottomrule
\end{tabular*}
\end{table*}

\begin{table*}[ht]
\centering
\caption{Performance for $\Delta$Pos models with TFiLM layers (+T) whose user McLayer generic mappings were set to identity (+U-identity), and when the hidden dimension of the decoder LSTM was set to 476, such that its FLOP count is reduced by the FLOP count of the two GRU TFiLM layers (+$d_{\mathrm{h}}=476$).
Each GRU TFiLM layer has $\approx 6.6\%$ the floating point operation (FLOP) count of the 512-dimensional two-layer decoder LSTM. Results in this table do not use persistent reference pose inputs.
The +$d_{\mathrm{h}}=476$ conditions did not perform significantly differently from their $\Delta$Pos +U +TFiLM and $\Delta$Pos +U +S +TFiLM counterparts ($p > 0.06$ for all comparisons, paired Wilcoxon signed rank test).
}
\label{tab:id_hdim_results}
\begin{tabular*}{\textwidth}{@{\extracolsep{\fill}}l c c c c c c}
\toprule
& \multicolumn{2}{c}{User-Stage} & \multicolumn{2}{c}{User} & \multicolumn{2}{c}{Stage} \\
\cmidrule(lr){2-3} \cmidrule(lr){4-5} \cmidrule(lr){6-7}
Model & AE ($^\circ$) & LD (mm) & AE ($^\circ$) & LD (mm) & AE ($^\circ$) & LD (mm) \\
\midrule

\multicolumn{7}{c}{\textbf{\textit{Tracking}}} \\

$\Delta$Pos +T +U & $9.57{\scriptscriptstyle\,\pm\,0.90}$ & $13.10{\scriptscriptstyle\,\pm\,1.24}$ & $7.00{\scriptscriptstyle\,\pm\,0.85}$ & $9.10{\scriptscriptstyle\,\pm\,1.40}$ & $9.75{\scriptscriptstyle\,\pm\,1.31}$ & $13.00{\scriptscriptstyle\,\pm\,1.68}$ \\

\hspace{8pt} +U-identity & $9.57{\scriptscriptstyle\,\pm\,0.89}$ & $13.09{\scriptscriptstyle\,\pm\,1.24}$ & $6.98{\scriptscriptstyle\,\pm\,0.87}$ & $9.07{\scriptscriptstyle\,\pm\,1.41}$ & $9.72{\scriptscriptstyle\,\pm\,1.31}$ & $12.94{\scriptscriptstyle\,\pm\,1.67}$ \\

\hspace{8pt} +$d_{\mathrm{h}}=476$ & $9.55{\scriptscriptstyle\,\pm\,0.89}$ & $13.08{\scriptscriptstyle\,\pm\,1.26}$ & $6.99{\scriptscriptstyle\,\pm\,0.84}$ & $9.09{\scriptscriptstyle\,\pm\,1.37}$ & $9.73{\scriptscriptstyle\,\pm\,1.33}$ & $12.98{\scriptscriptstyle\,\pm\,1.70}$ \\
\arrayrulecolor{lightgray}
\cmidrule(lr){1-7}
\arrayrulecolor{black}
$\Delta$Pos +T +U +S & $9.45{\scriptscriptstyle\,\pm\,0.90}$ & $12.95{\scriptscriptstyle\,\pm\,1.28}$ & $6.95{\scriptscriptstyle\,\pm\,0.83}$ & $9.05{\scriptscriptstyle\,\pm\,1.35}$ & $9.66{\scriptscriptstyle\,\pm\,1.30}$ & $12.86{\scriptscriptstyle\,\pm\,1.64}$ \\
\hspace{8pt} +U-identity & $9.47{\scriptscriptstyle\,\pm\,0.88}$ & $12.92{\scriptscriptstyle\,\pm\,1.28}$ & $6.96{\scriptscriptstyle\,\pm\,0.83}$ & $9.02{\scriptscriptstyle\,\pm\,1.35}$ & $9.66{\scriptscriptstyle\,\pm\,1.31}$ & $12.85{\scriptscriptstyle\,\pm\,1.66}$ \\
\hspace{8pt} +$d_{\mathrm{h}}=476$ & $9.46{\scriptscriptstyle\,\pm\,0.91}$ & $12.91{\scriptscriptstyle\,\pm\,1.32}$ & $6.96{\scriptscriptstyle\,\pm\,0.84}$ & $9.03{\scriptscriptstyle\,\pm\,1.38}$ & $9.66{\scriptscriptstyle\,\pm\,1.31}$ & $12.84{\scriptscriptstyle\,\pm\,1.66}$ \\

\midrule 

\multicolumn{7}{c}{\textbf{\textit{Regression}}} \\
$\Delta$Pos +T +U & $13.57{\scriptscriptstyle\,\pm\,1.25}$ & $18.02{\scriptscriptstyle\,\pm\,1.79}$ & $11.11{\scriptscriptstyle\,\pm\,1.08}$ & $13.87{\scriptscriptstyle\,\pm\,1.50}$ & $13.42{\scriptscriptstyle\,\pm\,1.59}$ & $17.48{\scriptscriptstyle\,\pm\,2.10}$ \\
\hspace{8pt} +U-identity & $13.54{\scriptscriptstyle\,\pm\,1.29}$ & $18.02{\scriptscriptstyle\,\pm\,1.84}$ & $11.05{\scriptscriptstyle\,\pm\,1.08}$ & $13.83{\scriptscriptstyle\,\pm\,1.53}$ & $13.42{\scriptscriptstyle\,\pm\,1.63}$ & $17.48{\scriptscriptstyle\,\pm\,2.16}$ \\
\hspace{8pt} +$d_{\mathrm{h}}=476$ & $13.60{\scriptscriptstyle\,\pm\,1.28}$ & $18.05{\scriptscriptstyle\,\pm\,1.85}$ & $11.09{\scriptscriptstyle\,\pm\,1.07}$ & $13.84{\scriptscriptstyle\,\pm\,1.42}$ & $13.42{\scriptscriptstyle\,\pm\,1.61}$ & $17.49{\scriptscriptstyle\,\pm\,2.11}$ \\
\arrayrulecolor{lightgray}
\cmidrule(lr){1-7}
\arrayrulecolor{black}
$\Delta$Pos +T +U +S & $13.67{\scriptscriptstyle\,\pm\,1.24}$ & $18.30{\scriptscriptstyle\,\pm\,1.86}$ & $11.07{\scriptscriptstyle\,\pm\,1.02}$ & $13.90{\scriptscriptstyle\,\pm\,1.40}$ & $13.67{\scriptscriptstyle\,\pm\,1.64}$ & $17.85{\scriptscriptstyle\,\pm\,2.10}$ \\
\hspace{8pt} +U-identity & $13.65{\scriptscriptstyle\,\pm\,1.27}$ & $18.24{\scriptscriptstyle\,\pm\,1.89}$ & $11.07{\scriptscriptstyle\,\pm\,1.02}$ & $13.89{\scriptscriptstyle\,\pm\,1.35}$ & $13.66{\scriptscriptstyle\,\pm\,1.64}$ & $17.90{\scriptscriptstyle\,\pm\,2.12}$ \\
\hspace{8pt} +$d_{\mathrm{h}}=476$ & $13.65{\scriptscriptstyle\,\pm\,1.19}$ & $18.26{\scriptscriptstyle\,\pm\,1.77}$ & $11.03{\scriptscriptstyle\,\pm\,1.01}$ & $13.85{\scriptscriptstyle\,\pm\,1.38}$ & $13.66{\scriptscriptstyle\,\pm\,1.64}$ & $17.83{\scriptscriptstyle\,\pm\,2.13}$ \\

\bottomrule
\end{tabular*}
\end{table*}

\begin{table*}[ht]
\centering
\caption{Performance for PI-EMG-U without persistent reference pose inputs when the generic probability $p_g$ is varied. Our main results use $p_g=0.25$, which was chosen using the validation loss from a preliminary hyperparameter sweep (Table \ref{tab:validation_losses}) 
}
\label{tab:user_probability}
\begin{tabular*}{\textwidth}{@{\extracolsep{\fill}}l c c c c c c}
\toprule
& \multicolumn{2}{c}{User-Stage} & \multicolumn{2}{c}{User} & \multicolumn{2}{c}{Stage} \\
\cmidrule(lr){2-3} \cmidrule(lr){4-5} \cmidrule(lr){6-7}
Model & AE ($^\circ$) & LD (mm) & AE ($^\circ$) & LD (mm) & AE ($^\circ$) & LD (mm) \\
\midrule

\multicolumn{7}{c}{\textbf{\textit{Tracking}}} \\
$p_g=0.01$ & $10.00{\scriptscriptstyle\,\pm\,0.96}$ & $13.77{\scriptscriptstyle\,\pm\,1.34}$ & $7.25{\scriptscriptstyle\,\pm\,0.87}$ & $9.54{\scriptscriptstyle\,\pm\,1.40}$ & $10.59{\scriptscriptstyle\,\pm\,1.53}$ & $14.28{\scriptscriptstyle\,\pm\,1.94}$ \\
$p_g=0.125$ & $\textbf{9.55}{\scriptscriptstyle\,\pm\,0.90}$ & $13.11{\scriptscriptstyle\,\pm\,1.24}$ & $7.01{\scriptscriptstyle\,\pm\,0.85}$ & $9.15{\scriptscriptstyle\,\pm\,1.39}$ & $9.86{\scriptscriptstyle\,\pm\,1.34}$ & $13.20{\scriptscriptstyle\,\pm\,1.72}$ \\
$p_g=0.25$ & $9.57{\scriptscriptstyle\,\pm\,0.90}$ & $\textbf{13.10}{\scriptscriptstyle\,\pm\,1.24}$ & $\textbf{7.00}{\scriptscriptstyle\,\pm\,0.85}$ & $\textbf{9.10}{\scriptscriptstyle\,\pm\,1.40}$ & $9.75{\scriptscriptstyle\,\pm\,1.31}$ & $13.00{\scriptscriptstyle\,\pm\,1.68}$ \\
$p_g=0.5$ & $9.68{\scriptscriptstyle\,\pm\,0.93}$ & $13.27{\scriptscriptstyle\,\pm\,1.31}$ & $7.06{\scriptscriptstyle\,\pm\,0.87}$ & $9.20{\scriptscriptstyle\,\pm\,1.43}$ & $\textbf{9.71}{\scriptscriptstyle\,\pm\,1.31}$ & $\textbf{12.98}{\scriptscriptstyle\,\pm\,1.69}$ \\

\midrule 

\multicolumn{7}{c}{\textbf{\textit{Regression}}} \\
$p_g=0.01$ & $14.22{\scriptscriptstyle\,\pm\,1.43}$ & $19.23{\scriptscriptstyle\,\pm\,2.16}$ & $11.51{\scriptscriptstyle\,\pm\,1.03}$ & $14.65{\scriptscriptstyle\,\pm\,1.39}$ & $14.86{\scriptscriptstyle\,\pm\,2.31}$ & $19.70{\scriptscriptstyle\,\pm\,2.83}$ \\
$p_g=0.125$ & $13.73{\scriptscriptstyle\,\pm\,1.26}$ & $18.39{\scriptscriptstyle\,\pm\,1.84}$ & $11.15{\scriptscriptstyle\,\pm\,1.01}$ & $14.07{\scriptscriptstyle\,\pm\,1.40}$ & $13.85{\scriptscriptstyle\,\pm\,1.69}$ & $18.20{\scriptscriptstyle\,\pm\,2.22}$ \\
$p_g=0.25$ & $\textbf{13.57}{\scriptscriptstyle\,\pm\,1.25}$ & $\textbf{18.02}{\scriptscriptstyle\,\pm\,1.79}$ & $\textbf{11.11}{\scriptscriptstyle\,\pm\,1.08}$ & $\textbf{13.87}{\scriptscriptstyle\,\pm\,1.50}$ & $13.42{\scriptscriptstyle\,\pm\,1.59}$ & $17.48{\scriptscriptstyle\,\pm\,2.10}$ \\
$p_g=0.5$ & $13.78{\scriptscriptstyle\,\pm\,1.31}$ & $18.34{\scriptscriptstyle\,\pm\,1.93}$ & $11.17{\scriptscriptstyle\,\pm\,1.15}$ & $13.96{\scriptscriptstyle\,\pm\,1.59}$ & $\textbf{13.28}{\scriptscriptstyle\,\pm\,1.60}$ & $\textbf{17.31}{\scriptscriptstyle\,\pm\,2.12}$ \\

\bottomrule
\end{tabular*}
\end{table*}

\begin{table*}[ht]
\centering
\caption{Validation losses for selecting the generic routing probability hyperparameter $p_g$.
Each configuration was run on a single seed for a Pos +U +S model, and the validation loss is the weighted sum of multi-task losses.
These runs were executed on a divergent development branch, thus we interpret only their relative values, rather than their absolute values.
}
\label{tab:validation_losses}
\begin{tabular}{l | c c c c}
\toprule
\diagbox{Sample $p_g$ }{User $p_g$} & 0.125 & 0.25 & 0.5 & 0.75 \\
\toprule
0.25 & 0.316 & 0.312 & 0.314 & 0.316 \\
0.5 & 0.315 & 0.315 & 0.317 & 0.321 \\
0.75 & 0.317 & 0.315 & 0.319 & 0.323 \\
\bottomrule
\end{tabular}
\end{table*}

\begin{table*}[t!]
\caption{Stage-generalization results for $\Delta$Pos models using user-conditioned parameters when user-hand McLayers are applied as electrode mappings (+eU), feature mappings (+fU), or both (+U).
Additional configurations use sample-conditioned McLayers during training (+S) and causal temporal FiLM layers (+TFiLM).
Results in this table do not use persistent reference pose inputs.
}
\label{tab:subject_params_results}
\begin{tabular}{lcccc}
\toprule
& \multicolumn{2}{c}{Stage (generic)} & \multicolumn{2}{c}{Stage (personalized)} \\
\cmidrule(lr){2-3}  \cmidrule(lr){4-5} 
Model & AE ($^\circ$) & LD (mm) & AE ($^\circ$) & LD (mm)  \\
\midrule

\multicolumn{3}{c}{\textbf{\textit{Tracking}}} \\
$\Delta$Pos & $10.10{\scriptscriptstyle\,\pm\,1.36}$ & $13.56{\scriptscriptstyle\,\pm\,1.75}$ & --- & --- \\
\arrayrulecolor{lightgray}
\cmidrule(lr){1-5}
\arrayrulecolor{black}
\hspace{8pt} +eU & $10.08{\scriptscriptstyle\,\pm\,1.35}$ & $13.54{\scriptscriptstyle\,\pm\,1.72}$ & $9.65{\scriptscriptstyle\,\pm\,1.29}$ & $12.84{\scriptscriptstyle\,\pm\,1.65}$ \\
\hspace{8pt} +fU & $9.98{\scriptscriptstyle\,\pm\,1.34}$ & $13.37{\scriptscriptstyle\,\pm\,1.72}$ & $9.94{\scriptscriptstyle\,\pm\,1.41}$ & $13.37{\scriptscriptstyle\,\pm\,1.90}$ \\
\hspace{8pt} +U & $9.95{\scriptscriptstyle\,\pm\,1.33}$ & $13.34{\scriptscriptstyle\,\pm\,1.70}$ & $9.85{\scriptscriptstyle\,\pm\,1.40}$ & $13.25{\scriptscriptstyle\,\pm\,1.92}$ \\
\hspace{8pt} +U: $p_g = 0.01$, +TFiLM & $10.59{\scriptscriptstyle\,\pm\,1.53}$ & $14.28{\scriptscriptstyle\,\pm\,1.94}$ & $10.18{\scriptscriptstyle\,\pm\,1.46}$ & $13.71{\scriptscriptstyle\,\pm\,2.01}$ \\
\hspace{8pt} +U: $p_g = 0.125$, +TFiLM & $9.86{\scriptscriptstyle\,\pm\,1.34}$ & $13.20{\scriptscriptstyle\,\pm\,1.72}$ & $9.98{\scriptscriptstyle\,\pm\,1.43}$ & $13.42{\scriptscriptstyle\,\pm\,1.94}$ \\
\hspace{8pt} +U, +TFiLM $(p_g = 0.25)$ & $9.75{\scriptscriptstyle\,\pm\,1.31}$ & $13.00{\scriptscriptstyle\,\pm\,1.68}$ & $9.72{\scriptscriptstyle\,\pm\,1.39}$ & $13.05{\scriptscriptstyle\,\pm\,1.89}$ \\
\hspace{8pt} +U: $p_g = 0.5$, +TFiLM & $9.71{\scriptscriptstyle\,\pm\,1.31}$ & $12.98{\scriptscriptstyle\,\pm\,1.69}$ & $9.64{\scriptscriptstyle\,\pm\,1.36}$ & $12.96{\scriptscriptstyle\,\pm\,1.83}$ \\

\hspace{8pt} +S & $9.81{\scriptscriptstyle\,\pm\,1.31}$ & $13.11{\scriptscriptstyle\,\pm\,1.66}$ & --- & --- \\
\hspace{8pt} +U, +S & $9.96{\scriptscriptstyle\,\pm\,1.34}$ & $13.41{\scriptscriptstyle\,\pm\,1.70}$ & $9.43{\scriptscriptstyle\,\pm\,1.34}$ & $12.69{\scriptscriptstyle\,\pm\,1.82}$ \\
\hspace{8pt} +U, +S, +TFiLM & $\textbf{9.66}{\scriptscriptstyle\,\pm\,1.30}$ & $\textbf{12.86}{\scriptscriptstyle\,\pm\,1.64}$ & $\textbf{9.20}{\scriptscriptstyle\,\pm\,1.33}$ & $\textbf{12.33}{\scriptscriptstyle\,\pm\,1.80}$ \\
\midrule \multicolumn{3}{c}{\textbf{\textit{Regression}}} \\
$\Delta$Pos & $13.89{\scriptscriptstyle\,\pm\,1.63}$ & $18.31{\scriptscriptstyle\,\pm\,2.16}$ & --- & --- \\
\arrayrulecolor{lightgray}
\cmidrule(lr){1-5}
\arrayrulecolor{black}
\hspace{8pt} +eU & $13.61{\scriptscriptstyle\,\pm\,1.65}$ & $17.93{\scriptscriptstyle\,\pm\,2.21}$ & $12.60{\scriptscriptstyle\,\pm\,1.62}$ & $16.47{\scriptscriptstyle\,\pm\,2.22}$ \\
\hspace{8pt} +fU & $13.85{\scriptscriptstyle\,\pm\,1.62}$ & $18.31{\scriptscriptstyle\,\pm\,2.14}$ & $12.39{\scriptscriptstyle\,\pm\,1.77}$ & $16.58{\scriptscriptstyle\,\pm\,2.45}$ \\
\hspace{8pt} +U & $13.84{\scriptscriptstyle\,\pm\,1.65}$ & $18.19{\scriptscriptstyle\,\pm\,2.22}$ & $12.13{\scriptscriptstyle\,\pm\,1.74}$ & $16.19{\scriptscriptstyle\,\pm\,2.42}$ \\
\hspace{8pt} +U: $p_g = 0.01$, +TFiLM & $14.86{\scriptscriptstyle\,\pm\,2.31}$ & $19.70{\scriptscriptstyle\,\pm\,2.83}$ & $12.24{\scriptscriptstyle\,\pm\,1.77}$ & $16.36{\scriptscriptstyle\,\pm\,2.44}$ \\
\hspace{8pt} +U: $p_g = 0.125$, +TFiLM & $13.85{\scriptscriptstyle\,\pm\,1.69}$ & $18.20{\scriptscriptstyle\,\pm\,2.22}$ & $12.17{\scriptscriptstyle\,\pm\,1.77}$ & $16.28{\scriptscriptstyle\,\pm\,2.43}$ \\
\hspace{8pt} +U, +TFiLM $(p_g = 0.25)$ & $13.42{\scriptscriptstyle\,\pm\,1.59}$ & $17.48{\scriptscriptstyle\,\pm\,2.10}$ & $11.98{\scriptscriptstyle\,\pm\,1.73}$ & $15.96{\scriptscriptstyle\,\pm\,2.40}$ \\
\hspace{8pt} +U: $p_g = 0.5$, +TFiLM & $\textbf{13.28}{\scriptscriptstyle\,\pm\,1.60}$ & $\textbf{17.31}{\scriptscriptstyle\,\pm\,2.12}$ & $12.08{\scriptscriptstyle\,\pm\,1.72}$ & $16.07{\scriptscriptstyle\,\pm\,2.37}$ \\

\hspace{8pt} +S & $13.79{\scriptscriptstyle\,\pm\,1.57}$ & $18.17{\scriptscriptstyle\,\pm\,2.08}$ & --- & --- \\
\hspace{8pt} +U, +S & $14.20{\scriptscriptstyle\,\pm\,1.74}$ & $18.71{\scriptscriptstyle\,\pm\,2.24}$ & $12.02{\scriptscriptstyle\,\pm\,1.71}$ & $16.03{\scriptscriptstyle\,\pm\,2.35}$ \\
\hspace{8pt} +U, +S, +TFiLM & $13.67{\scriptscriptstyle\,\pm\,1.64}$ & $17.85{\scriptscriptstyle\,\pm\,2.10}$ & $\textbf{11.81}{\scriptscriptstyle\,\pm\,1.69}$ & $\textbf{15.72}{\scriptscriptstyle\,\pm\,2.31}$ \\

\bottomrule
\end{tabular}
\end{table*}

\end{document}